\documentclass[12pt]{article}
\usepackage[T1]{fontenc}
\usepackage{lmodern}

\usepackage{sectsty}
\allsectionsfont{\textsf}
\sectionfont{\centering\sffamily}
\subsectionfont{\centering\sffamily}
\subsubsectionfont{\centering\sffamily}

\usepackage{etoolbox}
\usepackage{mathptmx}
\patchcmd{\abstract}{\sfshape\abstractname}{{\sffamily \abstractname}}{}{}

\usepackage{amssymb}
\usepackage{bm}
\usepackage[cmex10]{amsmath}
\DeclareMathOperator*{\argmax}{arg\,max}
\usepackage{empheq}
\usepackage{amsthm}
\usepackage{mathtools}
\usepackage{setspace}
\usepackage[longnamesfirst]{natbib}
\usepackage{xcolor}
\usepackage[%
 setpagesize=false,%
 bookmarks=true,%
 bookmarksdepth=tocdepth,%
 bookmarksnumbered=true,%
 colorlinks=true,
 citecolor=black,
 urlcolor=blue,
 linkcolor=blue,%
 pagebackref=false, % disabled for journal submission (avoids "[Cited on pp...]" annotations in the bibliography)
 pdftitle={},%
 pdfsubject={},%
 pdfauthor={},%
 pdfkeywords={}%
]{hyperref}
\usepackage{hypernat}
\usepackage[margin= 1in]{geometry}
\usepackage{latexsym}
\usepackage[hiresbb]{graphicx}
\graphicspath{{figures/}}
\usepackage[utf8]{inputenc}
\usepackage{booktabs}
\usepackage{multirow}
\usepackage{tikz}
\usetikzlibrary{decorations.pathreplacing}

\theoremstyle{plain}
\newtheorem{proposition}{Proposition}
\newtheorem{lemma}{Lemma}

\theoremstyle{definition}

\newtheorem{assumption}{Assumption}
\newtheorem{example}{Example}

\DeclareMathOperator{\CE}{CE}

\begin{document}
\title{\textsf{\LARGE Model Misspecification and the Annuity Puzzle: Why Demand for Level Annuities Vanishes}}
\author{
\textsc{Yosuke Hashidate}$^{a,*}$ \quad \textsc{Takumi Yamaguchi}$^{b}$ \\[1.5ex]
{\footnotesize $^{a}$Faculty of Economics, Sophia University, 7-1 Kioi-cho, Chiyoda-ku, Tokyo 102-8554, Japan} \\
{\footnotesize $^{b}$Faculty of Science and Technology, Sophia University, 7-1 Kioi-cho, Chiyoda-ku, Tokyo 102-8554, Japan} \\[1ex]
{\footnotesize $^{*}$Corresponding author.} \\
{\footnotesize Email addresses: \texttt{hashidate@sophia.ac.jp} (Y.~Hashidate),} \\
{\footnotesize \texttt{t-yamaguchi-6p2@eagle.sophia.ac.jp} (T.~Yamaguchi)}
}
\date{}
\maketitle

\begin{abstract}
Retirees rarely buy life annuities, even though their average survival expectations at retirement are close to those implied by life tables. We show that fear that the life table is misspecified, modeled by multiplier preferences, can explain low annuity demand without any bias in beliefs. Because being alive is valued above being dead, the worst case shifts probability toward early death. A household that fears misspecification therefore wants a consumption path that declines with age, which a level annuity bought at retirement cannot deliver. In a static comparison, the household prefers the fair lump sum to the annuity exactly when its fear exceeds a unique threshold. In a dynamic consumption--saving model, demand for the annuity converges to zero as the fear grows, even without a bequest motive; with fair prices and an interest rate that offsets impatience, demand is exactly zero only if wealth left at death has value. In a calibration with relative risk aversion near one, fear alone halves demand only if its worst case lies about ten years of life expectancy below the table, a larger shortfall than survey measures of pessimism. Alongside market loads, however, a moderate fear brings the money's worth at which demand halves into the observed range.
\end{abstract}
\noindent \emph{Keywords}: Annuity puzzle; Life annuity; Multiplier preferences; Robust control; Model misspecification; Life expectancy.

\noindent \emph{JEL Classification Numbers}: D81; G22; G51; J26.

\begin{flushright}
It is a well known fact that annuity contracts, other than in the form of group insurance through pension systems, are extremely rare. Why this should be so is a subject of considerable current interest. It is still ill-understood \citep{M_1986}.
\end{flushright}

\section{Introduction}
\label{introduction}

Under expected utility, a retiree who can buy a fairly priced life annuity should annuitize all of their wealth, because the annuity pays only while the retiree is alive and therefore earns a mortality credit that no bond can match \citep{Y_1965}. Market incompleteness weakens this conclusion without overturning it: when the available payout path differs from the desired consumption path, full annuitization is no longer optimal, but substantial partial annuitization remains optimal \citep{DBD_2005}. The fair price is computed from a life table, that is, from the force of mortality of the retiree's cohort. Explanations of why voluntary annuity markets are thin have relied on frictions that make wealth valuable outside the annuity, such as bequest motives \citep{L_2012}, minimum purchase requirements and liquidity needs \citep{P_2013}, stochastic mortality correlated with medical costs \citep{RS_2015}, or, more recently, on retirees who expect to die earlier than life tables predict \citep{OS_2023}.

Retirees near the age of annuitization, however, are on average at least as optimistic about their survival as life tables imply \citep{HMS_2019, BBM_2020}, and so are U.S.\ men at 50 \citep{BHM_2017}; pessimistic beliefs therefore cannot explain why so few of them annuitize. This discrepancy between accurate survival expectations and low annuity demand matters: after the pension freedoms introduced in the United Kingdom in 2015, the share of pension pots used to buy an annuity fell from over 90\% \citep{fca2017interim} to about 12\% \citep{fca2018retirement}, and in the United States only about 3.6\% of single retirees aged 65 to 69 own a life annuity \citep{L_2012}. In a stated-preference study with Canadians aged 55 to 75, \citet{BBM_2020} conclude that misperceptions of longevity risk cannot explain the low demand. In the Health and Retirement Study (HRS), \citet{B_2001} finds that subjective survival probabilities do not predict whether workers plan to annuitize their defined contribution balances, although those in poor health are less likely to do so. The question is why a household whose beliefs match the life table would decline a fairly priced annuity, and under what conditions it would stay out of the market altogether.

Expected utility cannot answer this question, because a household that evaluates an annuity with the life table always values its mortality credit, which leaves frictions as the only reason to decline it. A household can also hold the life table as its best estimate and still doubt it. Stated survival expectations are unstable: asking respondents how likely they are to live to an age rather than to die by it raises their implied life expectancy by seven to nine years \citep{PSSAJ_2013}, and individual reports are noisy and rounded \citep{Elder_2013, BHM_2017}.

Robust control \citep{HS_2001, HS_2008} represents exactly this combination of trust and doubt: a reference model together with a fear that the model is misspecified. In the closest robust analysis of annuitization, \citet{HH_2021} let a retiree with such a fear rebalance between bonds and instantaneous annuities at every date and show that the fear tilts optimal consumption toward early ages even with fair annuities, as rank-dependent probability weighting does in \citet{D_2015}; without a bequest motive their model implies full annuitization for any degree of fear, and with one, demand is exactly zero beyond a threshold. In a two-period model with smooth ambiguity preferences, \citet{dT_2018} show that, with any bequest motive, however weak, a strong enough aversion to ambiguous survival drives the demand for fairly priced annuities to zero: the household buys none, and would even sell annuities short if it could. \citet{LSS_2025}, comparing full with no annuitization in a recursive model, find that ambiguity raises the value of annuitization when the elasticity of intertemporal substitution is below one. What remains open is what this tilt does to the demand for the annuities that are actually sold, level life annuities bought at retirement, which pay the same amount at every date, when the household has no reason to hold wealth at death.

In this paper, we show that demand for a level annuity bought at retirement converges to zero as the fear that the life table is misspecified grows, even without a bequest motive. The reason is that such an annuity cannot follow the declining consumption path that the fear makes the household want. In what we call the fair benchmark, with fair prices and an interest rate that offsets impatience, demand is exactly zero only if wealth left at death has value. Following \citet{HH_2021}, and in light of \citet{SS_2019}, we normalize utility so that being alive is valued above being dead; the worst-case survival model chosen by multiplier preferences then shifts probability toward early death, the household discounts survival at worst-case rates while the annuity is priced at life-table rates, and a level annuity, which pays the same amount at every date and cannot be borrowed against, no longer matches the consumption it wants. In a static comparison, the household prefers the fair lump sum to the annuity exactly when its fear exceeds a unique threshold (Proposition~\ref{prop_static}). In a dynamic consumption--saving model, demand for the level annuity converges to zero as the fear grows (Proposition~\ref{prop_dynamic}(i)). Without a value of wealth at death the same household would annuitize all of its savings if it could buy one-period annuities (Proposition~\ref{rem_oneperiod}). In the fair benchmark, demand is exactly zero beyond a threshold if wealth left at death has value (under conditions on its size), and positive for every degree of fear if it has none (Proposition~\ref{prop_dynamic}(ii)--(iii)).

\begin{figure}[tbp]
\centering
\includegraphics[width=\textwidth]{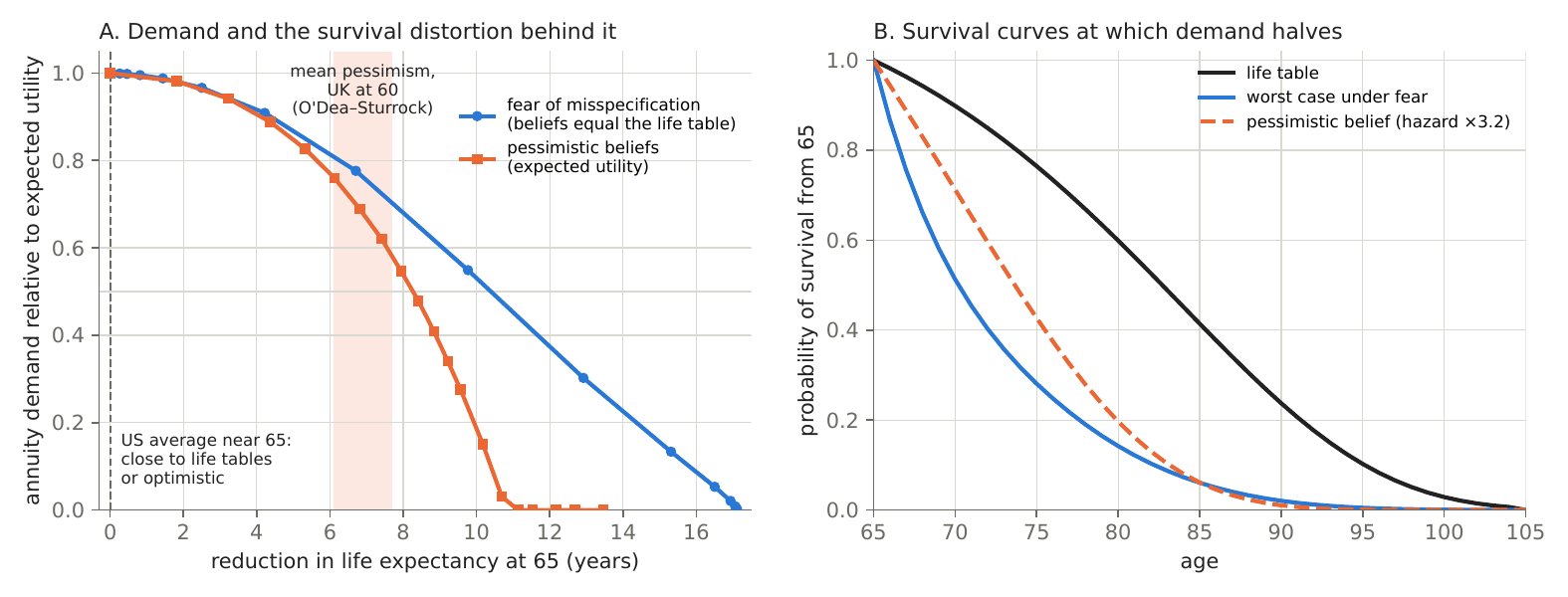}
\caption{Annuity demand under fear and under pessimistic beliefs}
\label{fig_intro}
\begin{minipage}{0.95\textwidth}
\footnotesize \textbf{Note:} Panel~A plots optimal annuity demand, relative to its expected-utility level, against the reduction in life expectancy at 65 of the survival model that drives it: the worst case along the optimal plan for a household that fears that the life table is misspecified (circles), and a uniformly scaled force of mortality for an expected-utility household with pessimistic beliefs (squares). Prices are fair under the life table and wealth at death has no value ($\nu=0$). Panel~B plots the survival curves at which demand halves. The shaded span marks the mean pessimism reported by \citet{OS_2023} for English respondents under 70, relative to life tables rescaled to the sample's mortality (Table~\ref{tab_survival_beliefs}); it is a benchmark for size, not an estimate for this model. Under pessimistic beliefs, demand is exactly zero once life expectancy is reduced by 10.8 years or more (Appendix~\ref{app:numerics}). Calibration (Section~\ref{sec_quant} and Appendix~\ref{app:numerics}): Gompertz male life table at 65 \citep{LSS_2025}, normalized hyperbolic absolute risk aversion (HARA) utility with $k=2$ and $k/A=7.5$, $\delta=e^{-0.03}$, interest rate $R=1/\delta$.
\end{minipage}
\end{figure}

In a calibration to the U.S.\ Gompertz life table of \citet{LSS_2025}, fear alone halves demand only if its worst case lies about ten years of life expectancy below the table, a larger shortfall than survey measures of pessimism, so fear alone does not account for low demand quantitatively (Figure~\ref{fig_intro}). Alongside market loads, a much smaller fear matters: one whose worst case lies five years below the table raises the money's worth at which demand halves into the range observed in annuity markets (Figure~\ref{fig_load}). Because the fear is a preference parameter rather than a belief, information that confirms the life table leaves annuity demand unchanged, and in the fair benchmark fear alone never drives demand to exactly zero, whereas sufficiently pessimistic beliefs do.

Our contribution is to show that the form of the contract determines what fear of misspecification does to annuity demand. The same fear under which the household would hold all its savings in one-period annuities makes demand for a level annuity bought at retirement vanish, without biased beliefs or a bequest motive. We also locate the boundary between vanishing demand and exact non-participation, or exact exit, and measure how fear interacts with the price loads of annuity markets. Relative to \citet{DBD_2005}, who trace partial annuitization to a mismatch between the level payout and the desired consumption path, fear generates such a mismatch and widens it until demand vanishes. Unlike in \citet{HH_2021}, who derive the tilt of consumption under fear, and in \citet{dT_2018}, whose zero demand, like that of \citet{HH_2021}, relies on a bequest motive, our household buys a level annuity once, and fear alone makes its demand vanish. A value of wealth at death then plays the role in our multi-period model that the bequest motive plays in theirs, turning vanishing demand into exact non-participation. Relative to \citet{OS_2023}, the household's reference model is the life table itself, which is consistent with the evidence that average beliefs at retirement are accurate, and fear generates pessimism endogenously, concentrated at early ages.

Our results bear on the literature on annuity demand with frictions, on subjective survival expectations, and on robust control and ambiguity in household finance, including models of annuitization under ambiguous life expectancy \citep{dT_2018, SS_2019, HH_2021, ABG_2022, LSS_2025} and of ambiguity-driven non-participation in asset markets \citep{DW_1992, EO_2009}; Section~\ref{sec_discussion} compares our results with the closest of these papers.

The remainder of the paper is organized as follows. Section~\ref{sec_model} sets up the model, Section~\ref{sec_static} presents the static result, and Section~\ref{sec_dynamic} presents the dynamic result. Section~\ref{sec_quant} measures the fear that halves demand on its own and together with price loads, Section~\ref{sec_discussion} discusses the assumptions and the closest literature, and Section~\ref{sec_conclusion} concludes. Proofs of the main results are in Appendix~\ref{app:proofs}.

\section{Model}
\label{sec_model}
The household takes the life table as its reference model but fears that the table is misspecified.

\paragraph{Survival and the life table.} The household's reference model is the survival distribution implied by a force of mortality, the same object that actuaries use to price annuities. Let $x$ be the age at retirement, $\lambda_{x+t}>0$ the force of mortality at age $x+t$, and
\begin{equation}
\label{eq:survival_prob_force_mortality}
p_t=\exp\Bigl(-\int_t^{t+1}\lambda_{x+s}\,ds\Bigr),\qquad t=0,\dots,T-2,\qquad p_{T-1}:=0,
\end{equation}
the probability of surviving from date $t$ to $t+1$, where $T\ge2$ is the number of dates, so that nobody survives to age $x+T$; since $\lambda>0$, we have $0<p_t<1$ for $t<T-1$, so the reference distribution below has full support. Write $S_t=\prod_{s<t}p_s$ for the probability of being alive at date $t$, with $S_0=1$. The state $\omega_\tau$, $\tau\in\{0,\dots,T-1\}$, means that date $\tau$ is the household's last date alive, $\Omega=\{\omega_0,\dots,\omega_{T-1}\}$, and the reference distribution over states is
\begin{equation}
\label{eq:pi_from_survival}
\pi(\omega_\tau)=S_\tau(1-p_\tau),\qquad \tau=0,\dots,T-1,
\end{equation}
which sums to one because $p_{T-1}=0$. In the calibration, the force of mortality follows the Gompertz law $\lambda_{x+t}=w_1e^{w_2(x+t)}$ with the parameters that \citet{LSS_2025} estimate from U.S.\ mortality data (Appendix~\ref{app:numerics}).

\paragraph{Fear of misspecification.} The household evaluates a survival-contingent plan by multiplier preferences \citep{HS_2001, S_2011_ECMA}, which penalize departures from the reference model by their relative entropy. If a plan yields discounted utility $V(\omega)$ in state $\omega$, its value is
\begin{equation}
\label{eq_mp}
W_\theta(V)=\min_{\mu\in\Delta(\Omega)}\Bigl\{\mathbb{E}_\mu[V]+\theta D_{\mathrm{KL}}(\mu\|\pi)\Bigr\}=-\theta\log\mathbb{E}_\pi\bigl[e^{-V/\theta}\bigr],
\end{equation}
where $D_{\mathrm{KL}}(\mu\|\pi)=\sum_\omega\mu(\omega)\log(\mu(\omega)/\pi(\omega))$. The minimum is attained by the worst-case model $\mu^*_\theta(\omega)\propto\pi(\omega)e^{-V(\omega)/\theta}$, which overweights states with low utility. The parameter $\theta\in(0,\infty]$ measures how much the household trusts the life table: as $\theta\to\infty$ the value converges to expected utility under $\pi$, and as $\theta\to0$ it converges to the utility of the worst state in the support of $\pi$; we set $W_\infty(V)=\mathbb{E}_\pi[V]$. Following \citet[ch.~1, p.~13]{HS_2008}, who describe $\theta$ as measuring the decision maker's concern about robustness to misspecification, we call $1/\theta$ the degree of fear of misspecification, or simply the degree of fear: a larger $1/\theta$ penalizes departures from the life table less and therefore admits more pessimistic worst cases. We treat $\theta$ as a preference parameter \citep{S_2011_ECMA}; the household's beliefs, represented by $\pi$, coincide with the life table.

The value \eqref{eq_mp} has an equivalent second-order expected-utility representation. Let $\phi_\theta(v)=-e^{-v/\theta}$, which is strictly increasing and concave. Then
\begin{equation}
\label{eq_soeu}
W_\theta(V)=\phi_\theta^{-1}\bigl(\mathbb{E}_\pi[\phi_\theta(V)]\bigr):
\end{equation}
the household first computes the discounted utility of a plan in each state and then aggregates these utilities across states with a concave second-order utility, whose curvature $1/\theta$, the degree of fear, measures how much the household dislikes not knowing which survival model is correct \citep{S_2011_ECMA}. The variational form \eqref{eq_mp} makes the worst-case survival model explicit, and the second-order form \eqref{eq_soeu} makes the role of $\theta$ as a taste explicit. By Jensen's inequality, $W_\theta(V)\le\mathbb{E}_\pi[V]$, and the difference $\eta_\theta(V)=\mathbb{E}_\pi[V]-W_\theta(V)\ge0$, which we call the misspecification premium, is the utility the household gives up because it does not fully trust the life table. It is zero when $V$ is constant across states, so a plan whose utility does not depend on the length of life carries no misspecification premium.

\paragraph{The value of being alive.} We normalize the utility of being dead to zero and flow utility to be positive.
\begin{assumption}[Value-of-life normalization]
\label{ass_vol}
Flow utility $u:[0,\infty)\to\mathbb{R}$ is strictly increasing, strictly concave and continuously differentiable, with $u(0)=0$ and $u'(0)<\infty$; the household receives no utility after death.
\end{assumption}
Under Assumption~\ref{ass_vol}, every additional period of life with positive consumption raises discounted utility, so being alive is better than being dead. \citet{HH_2021} make the same assumption, that life is a good, and \citet{SS_2019} show for constant relative risk aversion (CRRA) utility that the sign of flow utility determines whether the worst case shortens or lengthens life. The normalization is not a choice of units: the entropic value \eqref{eq_mp} is invariant to adding a constant to $V$, but adding a constant to $u$ shifts $V(\omega_\tau)$ by an amount that grows with $\tau$ and thus changes which states the worst case overweights. A simple example, used in Example~\ref{ex_static} and as a limiting case in the calibration, is normalized constant absolute risk aversion (CARA) utility,
\begin{equation}
\label{eq:cara_normalized}
u(c)=\frac{1-e^{-\alpha c}}{\alpha},\qquad\alpha>0,
\end{equation}
which satisfies Assumption~\ref{ass_vol} and converges to $u(c)=c$ as $\alpha\to0$.

\begin{figure}[tbp]
\centering
\begin{tikzpicture}[
    branch/.style={line width=0.9pt, black!75},
    node/.style={circle, draw, line width=0.6pt, fill=white, inner sep=0pt, minimum size=5pt},
    head/.style={font=\sffamily\bfseries\small, align=center}]
  \node[head] at (0,4.3) {act\\[2pt]$f$\\[2pt]lump sum};
  \draw[branch] (0,3.2) -- (0,0);
  \node[node] at (0,3.2) {};
  \node[left=2pt] at (0,1.6) {$1$};
  \node[below=3pt] at (0,0) {$a$};
  \node[head] at (5,4.3) {act\\[2pt]$g$\\[2pt]annuity};
  \draw[branch] (5,3.2) -- (3,0);
  \draw[branch] (5,3.2) -- (5,0);
  \draw[branch] (5,3.2) -- (7,0);
  \node[node] at (5,3.2) {};
  \node[left=1pt]  at (3.95,1.6) {$\omega_0$};
  \node[left=1pt]  at (5,1.6) {$\omega_\tau$};
  \node[right=1pt] at (6.05,1.6) {$\omega_{T-1}$};
  \node at (4.30,1.6) {$\cdots$};
  \node at (5.55,1.6) {$\cdots$};
  \node[below=3pt] at (3,0) {$b$};
  \node[below=3pt] (Bt) at (5,0) {$(b,\dots,b)$};
  \node[below=3pt] (BT) at (7,0) {$(b,\dots,b)$};
  \draw[decorate, decoration={brace, mirror, amplitude=4pt}] (Bt.south west) -- node[below=4pt] {$\scriptstyle \tau+1$} (Bt.south east);
  \draw[decorate, decoration={brace, mirror, amplitude=4pt}] (BT.south west) -- node[below=4pt] {$\scriptstyle T$} (BT.south east);
\end{tikzpicture}
\caption{The lump sum $f$ pays $a$ at retirement; the annuity $g$ pays $b$ at each of the $\tau+1$ dates at which the household is alive in state $\omega_\tau$.}
\label{fig_annuity}
\end{figure}
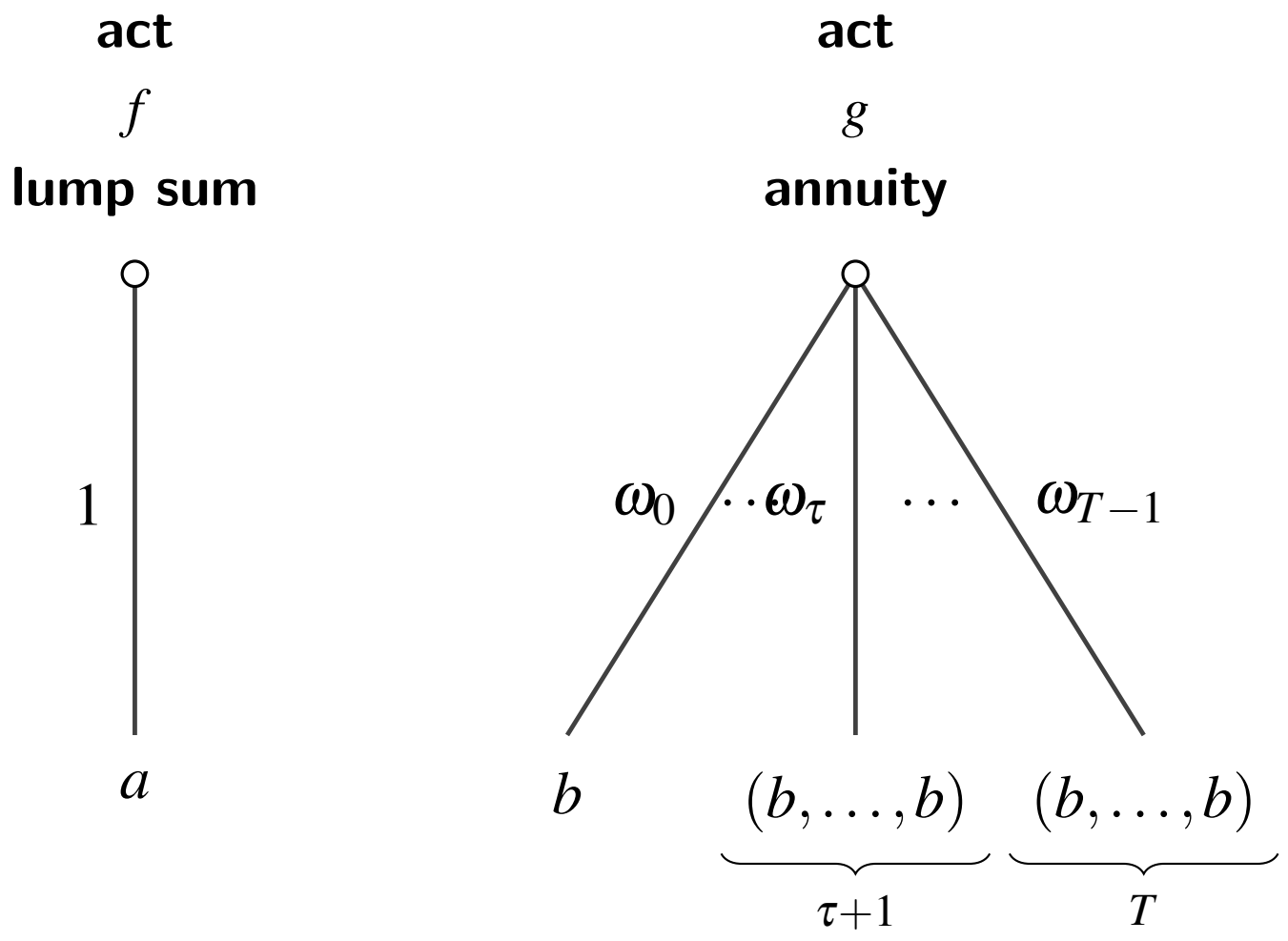

\paragraph{Annuity and lump sum.} At retirement the household chooses between two acts: a lump sum $f$ that pays $a$ at retirement, and a life annuity $g$ that pays $b$ at every date at which the household is alive (Figure~\ref{fig_annuity}). Throughout, the annuity is priced at its actuarially fair value under the reference model, using the interest rate $R$ at which the household can save,
\begin{equation}
\label{eq_fair}
a=qb,\qquad q=\sum_{t=0}^{T-1}R^{-t}S_t>1.
\end{equation}
The inequality $q>1$ holds because the first payment is made for sure and later payments are made with positive probability.

\section{Static comparison}
\label{sec_static}

Fear of misspecification makes an annuity look like a bet on a long life: beyond a threshold degree of fear, the household prefers a lump sum to a fairly priced annuity. To isolate the valuation of survival-contingent payments, this section compares the two acts of Figure~\ref{fig_annuity} as they stand: the lump sum is consumed at retirement, and the annuity is consumed as it is paid. With discount factor $\delta\in(0,1]$ and $R=1/\delta$, the discounted utilities in state $\omega_\tau$ are
\begin{equation}
\label{eq:annuity_value_tau}
V_f(\omega_\tau)=u(a),\qquad V_g(\omega_\tau)=u(b)\sum_{t=0}^{\tau}\delta^t,
\end{equation}
where $V_f$ does not depend on $\tau$ because $u(0)=0$. The annuity's utility rises with the length of life, while the lump sum's does not.

\begin{example}[Two death dates]
\label{ex_static}
Let the household die after date 0 or after date 1, each with probability $1/2$, and let $u(c)=1-e^{-c}$, $\delta=1$, $b=1$, and $a=1.5$, the fair lump sum. Expected utility favors the annuity ($0.948>0.777$). The worst case shifts probability toward early death, where the annuity has paid $b$ once. The robust value of the annuity, $W_\theta(V_g)$, rises strictly from the value of early death, $0.632$, to the expected utility, $0.948$, as $\theta$ increases, and it crosses $u(a)=0.777$ once, at $\bar\theta=0.229$. At the threshold the worst case assigns probability $0.06$, rather than $0.5$, to survival.
\end{example}

The example generalizes to any life table.

\begin{proposition}[A unique threshold]
\label{prop_static}
Under Assumption~\ref{ass_vol} and the fair price \eqref{eq_fair} with $R=1/\delta$, an expected-utility household strictly prefers the annuity, and there is a unique $\bar\theta\in(0,\infty)$ such that the household strictly prefers the lump sum if and only if $\theta<\bar\theta$. The threshold solves $W_{\bar\theta}(V_g)=u(a)$.
\end{proposition}

The threshold rests on three facts, proved in Appendix~\ref{app:proofs}. Expected utility favors the annuity because $\mathbb{E}_\pi[V_g]=q\,u(b)>u(qb)=u(a)$ by strict concavity and $u(0)=0$. The robust value $\theta\mapsto W_\theta(V_g)$ is strictly increasing, with derivative equal to the relative entropy of the worst case, which is positive because $V_g$ is not constant. It ranges from $u(b)<u(a)$, the value of the earliest death, to $\mathbb{E}_\pi[V_g]$. In terms of the variational formula \eqref{eq_mp}, the household prefers the lump sum exactly when the annuity is worth less than $u(a)$ under its worst-case survival model after the entropy penalty is paid; equivalently, by \eqref{eq_soeu}, when the misspecification premium $\eta_\theta(V_g)$ exceeds the expected-utility gain $\mathbb{E}_\pi[V_g]-u(a)$, while the lump sum carries no misspecification premium.

The value-of-life normalization fixes the direction of the reversal. Under the normalization, $V_g$ increases with the length of life, the worst case is pessimistic about survival, and the annuity is penalized. If instead flow utility were negative, as with CRRA utility $c^{1-\gamma}/(1-\gamma)$ and $\gamma>1$, a longer life would lower $V_g$, the worst case would overweight long lives, and the lump sum would never be preferred; Appendix~\ref{app:numerics} confirms numerically that no reversal occurs for $\gamma=2$ and $\gamma=5$ in a CRRA version of the static comparison, while it does for $\gamma<1$. The proposition also has a counterpart outside the puzzle: if prices are loaded enough that $u(a)\ge\mathbb{E}_\pi[V_g]$, the lump sum is chosen for every $\theta$, and fear plays no role.

The static comparison isolates the mechanism but rules out self-insurance through liquid savings, which the next section allows. It also overstates how much fear a reversal requires under realistic curvature. With the utility calibrated in Section~\ref{sec_quant}, a lump sum consumed at once is worth little, and the lump sum is preferred only when the worst case places almost all probability on death right after the first date (Appendix~\ref{app:numerics}). We therefore measure magnitudes in the dynamic model, in which the lump sum can be saved.

\section{Dynamic model}
\label{sec_dynamic}
Annuity demand vanishes, and in the fair benchmark is exactly zero only if wealth at death has value.

This holds even though the household chooses consumption each period and can save and dissave, so that liquid wealth could hedge the worst case.

\paragraph{Setup.} At retirement the household has wealth $a>0$ and buys an annuity stream $b\in[0,a/q]$ at cost $qb$. While alive at date $t$ it receives $b$, consumes $c_t\in[0,a_t+b]$, and carries $a_{t+1}=R(a_t+b-c_t)$ into the next date, with $a_0=a-qb$. If it dies after date $t$, its remaining wealth $a_{t+1}$ is worth $\nu\,u(a_{t+1})$, with $\nu\in[0,1]$; $\nu=0$ is the case without bequests, and $\nu>0$ captures a bequest motive or any other value of wealth at death. The household evaluates the continuation at each date by multiplier preferences over the next survival event,
\begin{equation}
\label{eq:bellman_dynamic_annuity}
W_t(a_t\,|\,b)=\max_{c_t\in[0,a_t+b]}\Bigl\{u(c_t)-\delta\theta\log\Bigl(p_t\,e^{-W_{t+1}(a_{t+1}|b)/\theta}+(1-p_t)\,e^{-\nu u(a_{t+1})/\theta}\Bigr)\Bigr\},
\end{equation}
with $W_T\equiv0$, and chooses $b^*\in\argmax_bW_0(a-qb\,|\,b)$. Equation~\eqref{eq:bellman_dynamic_annuity} applies the entropic value \eqref{eq_mp} date by date to the lottery over survival to $t+1$; since the continuation is discounted by $\delta$, the penalty on the relative entropy of each one-period distortion is $\delta\theta$ in units of date-$t$ utility. This recursive form is the standard dynamic version of multiplier preferences \citep[ch.~1]{HS_2008} and is dynamically consistent \citep{HS_2001}; it differs in general from applying \eqref{eq_mp} once to the distribution of the death date, as in Section~\ref{sec_static}. The objective $b\mapsto W_0(a-qb\,|\,b)$ is continuous by the maximum theorem and concave (Lemma~\ref{lem_concavity}), so the set of maximizers is a nonempty closed interval; our statements about $b^*$ hold for every maximizer. The worst-case probability of surviving from $t$ to $t+1$ is $p_t^*=p_te^{-W_{t+1}/\theta}/(p_te^{-W_{t+1}/\theta}+(1-p_t)e^{-\nu u(a_{t+1})/\theta})$, and $S^*_t=\prod_{s<t}p^*_s$ is the worst-case survival curve along the optimal plan.

The marginal value of the annuity at $b=0$ compares its cost, $(q-1)u'(c_0)$ after the first payment, with the worst-case value of the payments while alive. Two periods make the comparison explicit.

\begin{example}[Two periods]
\label{ex_dynamic}
Let the household live at date 0 and survive to date 1 with probability $p$, with $\delta R=1$ and $q=1+\delta p$. At $b=0$ with interior saving $a_1>0$, the first-order condition for $c_0$ gives the marginal value of the annuity,
\begin{equation*}
D=\delta\,u'(a_1)\bigl[p^*(1-p)-p\,\nu\,(1-p^*)\bigr],\qquad \frac{p^*}{1-p^*}=\frac{p}{1-p}\exp\Bigl\{-\frac{(1-\nu)\,u(a_1)}{\theta}\Bigr\}.
\end{equation*}
If $\nu=0$, then $D>0$ for every $\theta$: the annuity is always bought. If $0<\nu<1$, then $D>0$ if and only if $\theta>\theta_2=(1-\nu)u(a_1)/\log(1/\nu)$: the household leaves the market once the fear is strong enough. If $\nu=1$, then $D=0$ for every $\theta$, because wealth is equally valuable alive and dead.
\end{example}

The first two cases of the example extend to the general model; the third is special to two periods.

\begin{proposition}[Vanishing demand and exact non-participation]
\label{prop_dynamic}
Let Assumption~\ref{ass_vol} hold and the annuity be fairly priced, \eqref{eq_fair}.
\begin{enumerate}
\item[(i)] For every $\nu\in[0,1]$, $b^*(\theta)\to0$ as $\theta\to0$.
\item[(ii)] If $0<\nu<1$, $\delta\nu R\,u'(0)>u'(a)$ and $u'(0)>\delta\nu R\,u'(Ra)$, there is $\theta^{**}>0$ such that $b^*(\theta)=0$ for every $\theta<\theta^{**}$.
\item[(iii)] If $\nu=0$ and $\delta R=1$, then $b^*(\theta)>0$ for every $\theta\in(0,\infty]$.
\end{enumerate}
\end{proposition}

The proofs of parts (i) and (ii) (Appendix~\ref{app:proofs}) compare the robust problem with its limit, in which the household plans as if it will die after the first date. Part (i) follows because the entropic value is bounded below by the value of early death and above by that value plus $\theta\log(1/(1-p_0))$, so the household's objective converges uniformly to one that is strictly decreasing in $b$. Part (ii) adds that, when wealth at death has value and the early-death plan saves, survival remains strictly better than death along the robust plan, so the worst case puts vanishing weight on survival and the annuity's payments after the first date are worth nothing at the margin. Part (iii) shows that, without a value of wealth at death, survival does not remain strictly better than death: a household without an annuity eventually runs its liquid wealth down to zero, after which survival and death are equally valuable, the worst case stops tilting, and a small annuity is valued at reference survival probabilities.

\begin{figure}[tbp]
\centering
\includegraphics[width=\textwidth]{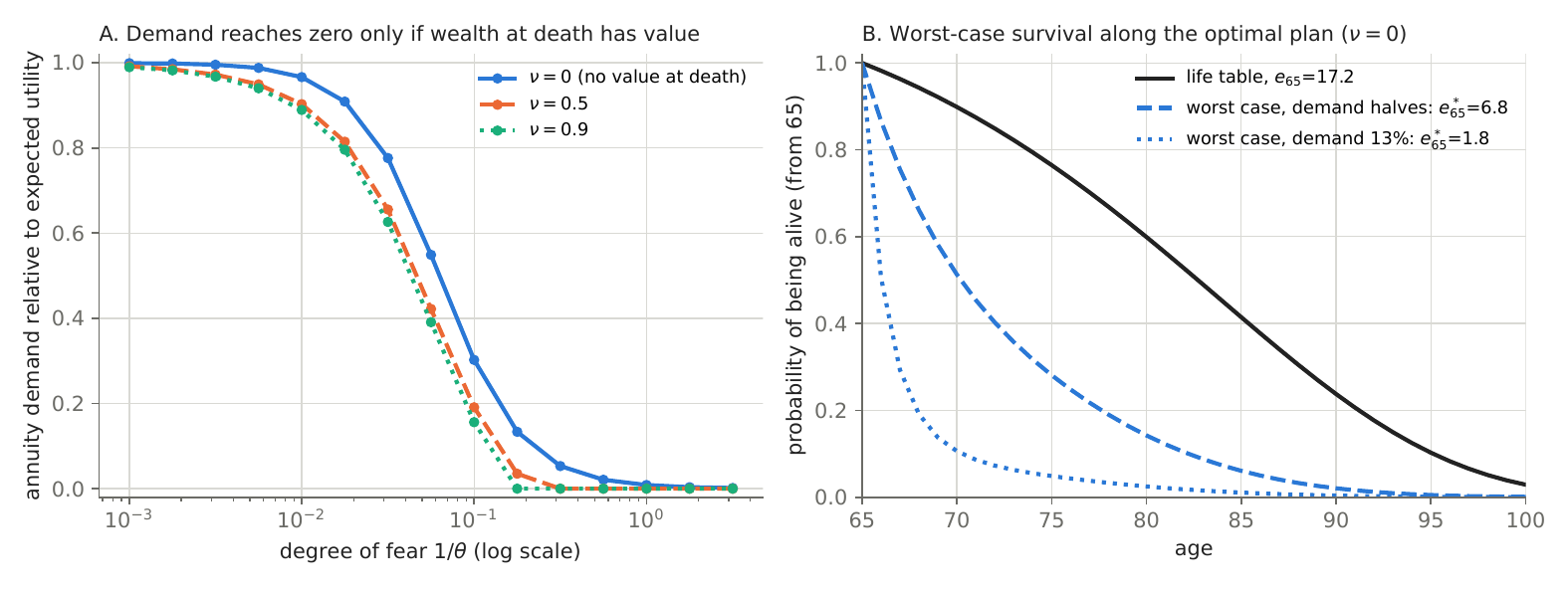}
\caption{Optimal annuity demand and the worst-case survival curve}
\label{fig_dynamic}
\begin{minipage}{0.95\textwidth}
\footnotesize \textbf{Note:} Panel~A: optimal annuity demand relative to its expected-utility level for three values of the value of wealth at death, $\nu=0$, $0.5$ and $0.9$. Panel~B: the life table and the worst-case survival curves $S^*_t$ along the optimal plan for $\nu=0$ at the points where demand halves ($1/\theta=0.063$) and falls to 13\% ($1/\theta=0.18$). Panel~A shows $1/\theta\le5$; Appendix~\ref{app:numerics} treats larger values with Lemma~\ref{lem_rightderiv}. Calibration as in Figure~\ref{fig_intro}.
\end{minipage}
\end{figure}

In the calibrated model, demand is exactly zero at a finite degree of fear for every positive value of wealth at death that we compute, including $\nu=1$, which part (ii) excludes (Figure~\ref{fig_dynamic}(A) and Appendix~\ref{app:numerics}). With $\nu=0$ demand declines smoothly and stays positive. In the calibration, $u'(a)$ is small, so the conditions of part (ii) hold for every $\nu\in(0.005,1)$; they are sufficient but not necessary. With $\nu=1$ the marginal value is zero in the two-period example, because the survivor consumes its wealth at once; with more periods the survivor spreads consumption over time, survival remains strictly better than death, and the worst case still tilts toward early death.

Part (iii) assumes the fair benchmark: fair prices \eqref{eq_fair} and $\delta R=1$. It uses $\delta R=1$ to sign the marginal value of payments after the household has run down its wealth; with $\delta R=0.99$, fair prices and $\nu=0$, demand falls much faster with the fear, and in the baseline it is exactly zero from $1/\theta\approx6.7$, beyond the range of Figure~\ref{fig_dynamic}(A) (Lemma~\ref{lem_rightderiv} and Appendix~\ref{app:numerics}).

Without a value of wealth at death, demand vanishes because fear interacts with the form of the contract. Suppose the household can instead buy one-period annuities. If it saves from $t$ to $t+1$, which by Proposition~\ref{rem_oneperiod} it does through annuities when $\nu=0$, it sets $u'(c_t)=\delta R\,(p^*_t/p_t)\,u'(c_{t+1})$, where $p^*_t$ is the worst-case probability of surviving to $t+1$ along the household's plan; this is the discrete-time counterpart of the consumption growth rate that \citet[Eq.~(46)]{HH_2021} derive with instantaneous annuities. Because saving makes survival valuable, $p^*_t<p_t$ for $\theta<\infty$, so with $\delta R=1$ consumption declines at every date at which the household saves. With one-period annuities and the degree of fear that halves demand for the level annuity, the household would consume 14.6 at 65 and 3.5 at 80, against a flat 7.4 under expected utility (Appendix~\ref{app:numerics}). A level annuity pays the same amount at every date and cannot be borrowed against, so the household cannot shift payments from late dates, when it values them least relative to their price, to early ones.

To see why, replace the level annuity by one-period annuities (recall that $0<p_t<1$ for $t<T-1$). At every date $t$ at which it is alive, the household chooses consumption $c_t\ge0$, a bond holding $y_t\ge0$ and, for $t<T-1$, an annuity holding $z_t\ge0$ ($z_{T-1}=0$), with $c_t+y_t+z_t=a_t$, $a_0=a$ and, after survival, $a_{t+1}=Ry_t+Rz_t/p_t$. The bond pays $R$ per unit at $t+1$ in either state; the annuity pays $R/p_t$ per unit at $t+1$ if the household survives and nothing otherwise, which is actuarially fair under the life table. Borrowing and the sale of annuities are ruled out. Since only the bond passes to the estate, the value function satisfies $\widehat W_t(a_t)=\max_{c_t,y_t,z_t}\bigl\{u(c_t)-\delta\theta\log\bigl(p_te^{-\widehat W_{t+1}(a_{t+1})/\theta}+(1-p_t)e^{-\nu u(Ry_t)/\theta}\bigr)\bigr\}$ with $\widehat W_T\equiv0$. For $\theta=\infty$, $\widehat W_t$ is the expected-utility value function.

\begin{proposition}[One-period annuities]
\label{rem_oneperiod}
In the one-period-annuity model above, let $\nu=0$. Then for every $\theta\in(0,\infty]$ an optimal plan exists, and every optimal plan holds no bond at any date $t<T-1$: the household holds all of its savings in one-period annuities. \end{proposition}

The proof is in Appendix~\ref{app:proofs}. The conclusion requires $\nu=0$: with $\nu>0$, the bond is the only asset that pays at death, and the household may hold it.

What fear deters is therefore the level form of the contract, not the annuitization of savings: with one-period annuities, the same household holds all of its savings in annuities, although it saves less. In the fair benchmark, exact non-participation in the level annuity also requires that wealth at death have value ($\nu>0$), as it does with a bequest motive.

\section{Quantitative analysis}
\label{sec_quant}

Fear needs a large survival distortion on its own and a small one alongside market loads. We calibrate the reference model to the U.S.\ Gompertz law estimated by \citet{LSS_2025} and measure the fear needed to move annuity demand at fair prices (Section~\ref{sec_quant_alone}) and with the price loads of annuity markets (Section~\ref{sec_quant_load}). We use their parameters, rather than re-fitting the law to another national life table, so that our magnitudes are directly comparable with theirs. Flow utility is normalized hyperbolic absolute risk aversion (HARA) utility, $u(c)=\frac{k}{A(k-1)}\bigl[1-(1+Ac/k)^{1-k}\bigr]$ with $k=2$ and $k/A=7.5$. This specification satisfies Assumption~\ref{ass_vol} and has relative risk aversion of about one at the consumption level of the expected-utility plan. The time discount factor is $\delta=e^{-0.03}$ with $R=1/\delta$ (Appendix~\ref{app:numerics}). Because $\theta$ has no natural unit, we translate it into the worst-case survival curve that it induces along the optimal plan and report the implied reduction in life expectancy at 65, $\Delta e_{65}$, together with the ratio $\lambda^*_{65}/\lambda_{65}$ of the worst-case to the reference force of mortality at 65, where we write $\lambda^*_{x+t}/\lambda_{x+t}=\log p^*_t/\log p_t$ for the ratio of the one-year integrated forces of mortality.

\subsection{Fear on its own}
\label{sec_quant_alone}

On its own, the fear that halves demand implies a worst case more pessimistic than measured beliefs. Its worst-case life expectancy at 65 is 10.4 years below that of the life table (6.8 against 17.2 years), and its probabilities of reaching 75 and 85 are 0.28 and 0.06, against 0.76 and 0.41. At about three times this fear ($1/\theta=0.18$), demand falls to 13\% of its expected-utility level at a shortfall of 15.4 years (Figures~\ref{fig_intro} and~\ref{fig_dynamic}(B)).

The worst case concentrates its pessimism at early ages. It multiplies the force of mortality by 7.9 at 65, 3.0 at 75, and 2.1 at 85, whereas the uniformly pessimistic belief that halves the demand of an expected-utility household multiplies the force of mortality by 3.2 at every age and lowers life expectancy by 8.3 years. This concentration arises because the household chooses the worst case against its own plan, and early deaths are the states in which an annuity has paid least.

Surveys measure smaller distortions on average, so fear alone accounts for low demand only if the household's fear implies a worst case about ten years below the life table. Average stated beliefs of U.S.\ households near 65 are close to life tables \citep{HMS_2019}, those of U.S.\ men at 50 are optimistic \citep{BHM_2017}, and even the English respondents of \citet{OS_2023}, who are pessimistic on average, report life expectancies 6.1 (men) to 7.7 (women) years below life tables rescaled to the sample's mortality (Table~\ref{tab_survival_beliefs}); because ages and countries differ, these are comparisons of magnitude. \citet{ILM_2011} find that, among stockholders in data from the English Longitudinal Study of Ageing (ELSA), participation rises with the subjective survival probability, although only 5.9\% of households receive income from voluntary annuities; in their life-cycle model, a subjective survival probability 10\% below the objective one drives annuity demand to zero. Unlike explanations that regard this pessimism as a bias in beliefs, our model generates it from doubt about a life table that the household holds as its best estimate. Section~\ref{sec_quant_load} shows that a much smaller fear matters alongside market loads.

% Table 1. Gaps are subjective minus objective (pp = percentage points; y = years). Sources verified from the PDFs (notes/literature_survival_beliefs.md).
\begin{table}[tbp]
\centering
\footnotesize
\caption{How large is the survival distortion behind low demand? Model versus survey evidence}
\label{tab_survival_beliefs}
\begin{tabular}{@{}p{3.7cm}p{3.1cm}lp{3.2cm}r@{}}
\toprule
Source & Data & Age & Measure & Gap \\
\midrule
\multicolumn{5}{@{}l}{\emph{This paper: survival model that drives demand, relative to the Gompertz life table (male, 65)}} \\
\quad Fear: demand halves & model & 65 & life expectancy & $-10.4$y \\
 & & & $\Pr(\text{alive at }75)$ & $-48$pp \\
 & & & $\Pr(\text{alive at }85)$ & $-35$pp \\
\quad Fear: demand at 13\% & model & 65 & life expectancy & $-15.4$y \\
 & & & $\Pr(\text{alive at }75)$ & $-72$pp \\
\quad Beliefs: demand halves & model & 65 & life expectancy & $-8.3$y \\
 & & & $\Pr(\text{alive at }75)$ & $-34$pp \\
\addlinespace
\multicolumn{5}{@{}l}{\emph{Average stated beliefs relative to life tables or realized survival}} \\
\quad \citet{HM_1995} & HRS 1992, US, men & 51--61 & $\Pr(75)$ / $\Pr(85)$ & $+2$ / $+13$pp \\
\quad \citet{Elder_2013} & HRS, US & 65 & $\Pr(75)$ vs.\ realized & $-11$pp \\
 & HRS 2006, US, men & 50--65 & $\Pr(75)$ / $\Pr(85)$ & $-8.5$ / $+6.6$pp \\
\quad \citet{BHM_2017} & HRS 1992--2008, US, men & 50 & life expectancy & $+1.5$y \\
\quad \citet{HMS_2019} & online panel, US & 28--78 & survival & $<0$ below 65; $\approx0$ at 68 \\
\quad \citet{WST_2015} & Australia, men & 65--69 & life expectancy & $-0.3$y \\
 & & & $\Pr(75)$ / $\Pr(85)$ & $-9.2$ / $-2.8$pp \\
\quad \citet{OS_2023} & ELSA, England, men & $<70$ & life expectancy & $-6.1$y \\
 & ELSA, England, women & $<70$ & life expectancy & $-7.7$y \\
\quad \citet{BBM_2020} & Canada, men & 65 & life expectancy & $\approx 0$ to $+7.5$y \\
\addlinespace
\multicolumn{5}{@{}l}{\emph{Instability of stated beliefs: same population, two wordings}} \\
\quad \citet{PSSAJ_2013}, Study 2 & online panel, US & 45--65 & life exp., live-to $-$ die-by & $7.4$y \\
 & & & $\Pr(85)$, live-to $-$ die-by & $22$pp \\
\bottomrule
\end{tabular}
\begin{minipage}{0.95\linewidth}
\vspace{3pt}\footnotesize
\textbf{Note:} Model rows use the dynamic model of Section~\ref{sec_dynamic} with the baseline calibration of Section~\ref{sec_quant} (normalized HARA utility, $k=2$, $k/A=7.5$, $\delta=e^{-0.03}$, $R=1/\delta$, $\nu=0$). \emph{Fear} rows report the worst-case survival model along the optimal plan; the \emph{Beliefs} row reports the uniformly scaled force of mortality at which an expected-utility household halves its demand. Survey rows report subjective minus objective values; ages, cohorts, benchmarks (period vs.\ cohort tables, realized deaths; for \citet{OS_2023}, life tables rescaled to the sample's mortality) and countries differ, so the rows are benchmarks for magnitude rather than estimates of the model's distortion.
\end{minipage}
\end{table}

Fear and pessimistic beliefs reduce demand alike for distortions of up to about four years, but they diverge at the margin of exit (Figure~\ref{fig_intro}(A)). A pessimistic belief that lowers life expectancy by about 11 years drives demand to exactly zero, because the household then regards the fairly priced annuity as sufficiently overpriced, whereas fear with no value of wealth at death never does in the fair benchmark (Proposition~\ref{prop_dynamic}(iii)).

The worst case is hard to reject from a single lifespan but not from a few. With one realized lifespan, the detection-error probability of distinguishing it from the life table is 26\%, above the probability of 0.1 that \citet[p.~1115]{HS_2011} regard as a reasonable lower bound for the models against which to be robust. With five independent lifespans it falls to 8\%, and with twenty to 0.2\% (Appendix~\ref{app:dep}). We therefore report life expectancy as the main measure of the distortion. A test based on repeated observations of aggregate mortality, which is closer to the original use of detection-error probabilities, is the subject of ongoing work.

The required distortion stays large across configurations and becomes small only near risk neutrality. Across the configurations with higher curvature, the interest rate of \citet{LSS_2025}, and the female life table, fear alone halves demand at a shortfall of 9.6 to 13.2 years, against 7.5 to 11.1 years for pessimistic beliefs; under normalized CARA utility with $\alpha=0.003$, whose relative risk aversion at the expected-utility consumption is about 0.02, both halve demand at 1.4 years (Table~\ref{tab_robustness} in Appendix~\ref{app:numerics}).

\subsection{Fear and price loads}
\label{sec_quant_load}

\begin{figure}[tbp]
\centering
\includegraphics[width=0.72\textwidth]{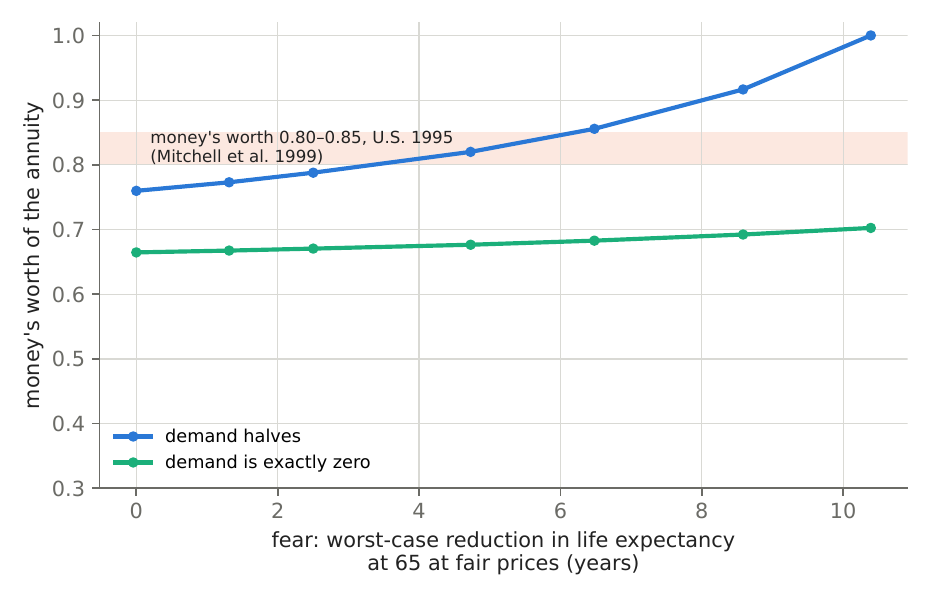}
\caption{Money's worth at which annuity demand halves or vanishes}
\label{fig_load}
\begin{minipage}{0.95\textwidth}
\footnotesize \textbf{Note:} Money's worth $1/(1+\ell)$ of an annuity priced at $q(1+\ell)$ at which optimal demand falls to half of its expected-utility level at fair prices, and to exactly zero, against the degree of fear, measured by the reduction in life expectancy at 65 of the worst case at fair prices. The shaded span is the range estimated by \citet{MPWB_1999} for U.S.\ annuities in 1995. Calibration as in Figure~\ref{fig_intro}, $\nu=0$.
\end{minipage}
\end{figure}

Fear and price loads reinforce each other: fear raises the money's worth at which demand halves into the observed range. Annuities are not sold at fair prices: \citet{MPWB_1999} estimate that a U.S.\ annuity returned between 80 and 85 cents per premium dollar in expected present value in 1995 for an individual drawn from the population. We let the household pay $q(1+\ell)$ per unit of annuity, so that its money's worth under the life table is $1/(1+\ell)$. Without fear, demand halves at a money's worth of 0.76; a fear whose worst case at fair prices lies five years below the life table raises it to 0.83, inside the measured range (Figure~\ref{fig_load}). Across the configurations of Table~\ref{tab_robustness}, a fear with a five-year worst-case shortfall raises the money's worth at which demand halves by 5 to 8 cents. This money's worth lies inside the measured range for the baseline, the interest rate of \citet{LSS_2025}, and the female life table, and below it for the two configurations with higher curvature (0.75 and 0.79).

By contrast, exact non-participation responds much less. The money's worth at which demand is exactly zero moves only from 0.66 to 0.70 as the fear grows to the level that halves demand at fair prices, so fear makes demand small at observed loads but does not by itself make households leave the market at those loads.

Like a price load, a value of wealth at death amplifies fear, but it does not make a small fear matter: with $\nu\le1$, demand halves at fair prices only once fear implies a shortfall of close to eight years (Figure~\ref{fig_bequest} in Appendix~\ref{app:numerics}).

\section{Discussion}
\label{sec_discussion}

\subsection{The role and limits of the assumptions}
The value-of-life normalization drives the direction of every result, and we regard it as a substantive assumption about the value of survival rather than as a choice of units. With time-additive utility, multiplier preferences are sensitive to the level of flow utility relative to the utility of death, which we normalize to zero, as \citet{HH_2021} do. With negative flow utility, as for CRRA utility with $\gamma>1$, the worst case would lengthen life \citep{SS_2019} and the lump sum would never be preferred in the static comparison (Section~\ref{sec_static}, Appendix~\ref{app:numerics}). In the recursive model of \citet{LSS_2025}, the direction depends on the elasticity of intertemporal substitution rather than on the sign of utility. Value-of-life models add a constant to flow utility to keep the value of survival positive, which is the role our normalization plays. Given this normalization, what fear does to annuity demand depends on the form of the contract.

Whether a household stays out of the market entirely thus turns on when it can buy and on the value of wealth at death, to which we turn next. We model the level life annuity bought at retirement, the product that retirees are offered in practice; with one-period annuities and no value of wealth at death, fear would not lower the share of savings held in annuities (Proposition~\ref{rem_oneperiod}), as in \citet{HH_2021}. Allowing purchases of level annuities at later dates, or payouts that decline with age, does not change the conclusion for the level annuity in the baseline calibration: demand still falls toward zero as the fear grows, although a payout that falls by 10\% a year roughly triples demand once fear is strong enough that the household no longer annuitizes fully ($1/\theta\ge0.18$ in Table~\ref{tab_contracts}). Exact non-participation, by contrast, depends on the single purchase at retirement: with $\nu=0.5$ and later purchases allowed, the household postpones a small purchase until its liquid wealth runs low, and demand is positive at every degree of fear that we compute. \citet{MY_2007} show that a retiree who can invest in a risky asset has an incentive to delay an irreversible all-or-nothing annuitization even without a bequest motive, whereas a retiree who can buy any amount at any time annuitizes a lump sum at once and buys more as wealth rises; our model has no risky asset, and in our computations, with $\nu=0$ the household buys only at retirement. In a life-cycle model with labor income risk, stocks, bonds and level life annuities that can be bought repeatedly, \citet{HoMS_2008} find that a considerable fraction of wealth is annuitized gradually, with every household starting to annuitize by age 70.

In the fair benchmark, the value of wealth at death separates vanishing demand from exact non-participation, and our results say nothing about the size of that value. Proposition~\ref{prop_dynamic} shows that a value of wealth at death that satisfies the conditions of part (ii) generates exact non-participation, and the calibration shows that the required fear falls as $\nu$ rises. Distinguishing a bequest motive from other reasons to value wealth at death, such as health expenditures, is outside the scope of the model.

The household's fear is a preference parameter, so the model is silent about where it comes from and how it varies across households. The worst-case survival model is endogenous: it depends on the household's plan and on the annuity it holds, and it is not a belief that a survey could elicit. The comparisons with measured beliefs in Section~\ref{sec_quant_alone} only gauge the size of the distortion.

We model the demand side only: we assume prices that are fair under the life table in the theoretical results, add a proportional load in Section~\ref{sec_quant_load}, and abstract from adverse selection and the insurer's own model uncertainty.

\subsection{Comparison with the closest work}

Among the closest papers, compared in Table~\ref{tab_compare}, only ours obtains vanishing demand for a fairly priced annuity without biased beliefs or a bequest motive.

\begin{table}[tbp]
\centering
\footnotesize
\caption{Assumptions and conclusions of the closest papers}
\label{tab_compare}
\begin{tabular}{@{}p{3.0cm}p{3.3cm}p{3.3cm}p{4.6cm}@{}}
\toprule
Paper & Beliefs & Source of low demand & Conclusion on annuity demand \\
\midrule
\citet{Y_1965} & life table & none & full annuitization \\
\citet{DBD_2005} & life table & incomplete markets & partial annuitization \\
\citet{L_2012}, \citet{P_2013} & life table & bequests; minimum purchase, liquidity & low or zero demand \\
\citet{OS_2023} & biased survival beliefs & pessimism & low demand \\
\citet{GLZ_2016} & biased survival beliefs & pessimism at younger ages & life-cycle saving (annuities not modeled) \\
\citet{dT_2012} & unknown survival probability (maxmin) & uncertainty aversion; bequest motive & demand negative (life insurance) \\
\citet{dT_2018} & ambiguous survival (smooth ambiguity) & ambiguity aversion; bequest motive & demand nonpositive beyond a threshold \\
\citet{ABG_2022} & ambiguous survival (smooth ambiguity) & ambiguity aversion & demand falls \\
\citet{LSS_2025} & life table with mortality ambiguity & none (fixed full vs.\ no annuity) & ambiguity raises the value of annuitization if the elasticity of intertemporal substitution is below one \\
\citet{HH_2021} & life table with fear of misspecification & bequest motive (instantaneous annuities) & full annuitization without bequests; zero demand beyond a threshold with bequests \\
This paper & life table with fear of misspecification & fear with a level annuity; value of wealth at death for exact non-participation & demand vanishes; in the fair benchmark, exact non-participation requires $\nu>0$ \\
\bottomrule
\end{tabular}
\end{table}

Under expected utility, low annuity demand comes from market frictions or bequest motives; in our model, it comes from the mismatch between fear and the level form of the contract. \citet{DBD_2005} and \citet{P_2013} explain partial annuitization and non-participation by such frictions. \citet{PNW_2016} find that, when retirees can save out of annuity income, as our household can, almost full annuitization remains optimal under background risk, moderate bequest motives and default risk; fear of misspecification overturns this conclusion for the level annuity. In our model, fear tilts the desired consumption path toward early dates, which a level annuity that cannot be borrowed against does not follow, so the mismatch that underlies partial annuitization in \citet{DBD_2005} grows with the fear until demand vanishes. \citet{L_2012} shows that bequest motives reduce annuity demand under expected utility; Proposition~\ref{prop_dynamic} shows that, under fear of misspecification, a value of wealth at death, such as a bequest motive, is what turns vanishing demand into exact non-participation, and in the fair benchmark nothing else does (part (iii)).

Whether fear of misspecification makes annuity demand vanish without a bequest motive depends on the form of the annuity contract. \citet{HH_2021} study a household that, like ours, holds the life table as its reference model and fears that it is misspecified, but that can rebalance between bonds and instantaneous annuities at every date in continuous time, with a penalty scaled by the utility loss of premature death. \citet{HH_2021} show that fear tilts optimal consumption toward early ages. Without a bequest motive their model implies full annuitization for any degree of fear, and with a bequest motive, demand is exactly zero beyond a threshold. Our household buys a level annuity once, which cannot follow that tilt, so fear alone makes its demand vanish, and a value of wealth at death plays the role of their bequest motive in generating exact non-participation. 

Both \citet{LSS_2025} and we use Hansen--Sargent robust control and perturb the survival model implied by a Gompertz force of mortality. Their worst case, however, is a longevity scenario when the elasticity of intertemporal substitution is below one, so mortality ambiguity raises the value of annuitization for those retirees. Our worst case shortens life because, with time-additive utility normalized as in Assumption~\ref{ass_vol}, early death is the state in which an annuity has paid least. \citet{YZ_2016} also obtain a longevity worst case: \citet{YZ_2016} introduce entropy-penalized ambiguity about a constant reference hazard rate into the problem of minimizing the probability of lifetime ruin; there the feared deviation is a lower hazard rate, with immortality as the worst case in the limit of extreme ambiguity aversion, and no annuity is available.

Fear and biased survival beliefs lower demand through different channels and make different predictions. \citet{OS_2023} attribute low demand to biased survival beliefs, and \citet{GLZ_2016} suggest that such beliefs could explain it, whereas our household holds the life table as its reference model. \citet{GLZ_2016} model survival beliefs as non-additive weights calibrated to survey responses; in their model and in \citet{GGLZ_2021}, respondents underestimate survival at younger ages and overestimate it at older ages. In our model the distortion is a worst case chosen against the household's own plan, and it is pessimistic at all ages and most pessimistic at the youngest ages. The two channels make different predictions: information about life expectancy would raise demand under survival pessimism but not under fear, and, in the fair benchmark, a sufficiently pessimistic belief drives demand to exactly zero without a value of wealth at death, whereas fear does not (Proposition~\ref{prop_dynamic}(iii) and Figure~\ref{fig_intro}(A)). Exact non-participation without a value of wealth at death would therefore point to biased beliefs or price loads, or to fear combined with an interest rate below the rate of time preference, rather than to fear alone.

Like smooth ambiguity aversion in \citet{ABG_2022}, fear of misspecification lowers saving and annuity holdings in our model with one-period annuities, but demand vanishes only for the level annuity. In a two-period model with a bond, an annuity and smooth ambiguity preferences, \citet{ABG_2022} show that, when the value of life is positive, ambiguity aversion reduces annuity holdings and, without a bequest motive, also reduces saving.

Proposition~\ref{prop_dynamic}(ii) is the counterpart, in a multi-period model with multiplier preferences, of the zero-annuitization result that \citet{dT_2018} obtain in a two-period model with a bond, an annuity and smooth ambiguity preferences. \citet{dT_2018} show that, at fair prices and under the assumption that being alive is better than being dead, the zero-annuitization strategy, which in their model includes selling annuities short, is optimal beyond a finite degree of ambiguity aversion, for an arbitrarily weak bequest motive that satisfies an Inada condition; in an earlier two-period model with a bequest motive, \citet{dT_2012} show that under maxmin preferences over the survival probability the household sells annuities short, that is, buys life insurance. In a laboratory experiment based on a two-period model with smooth ambiguity and a bequest motive, \citet{dAAT_2020} find that ambiguity-averse subjects invest less in annuities than ambiguity-neutral ones. In our model, Proposition~\ref{rem_oneperiod} shows that with one-period annuities and no value of wealth at death all savings are annuitized, and with $\delta R=1$ some saving is optimal (at zero saving both branches are worth zero, so the marginal value of saving is $\delta R\,u'(0)>u'(c_0)$), so that even with two periods exact non-participation in the fair benchmark requires a reason to hold wealth at death. Ambiguity-driven non-participation in asset markets \citep{DW_1992, EO_2009} arises from kinks in preferences; in the fair benchmark, our non-participation instead arises from the interaction of a smooth preference with a value of wealth at death.

\section{Conclusion}
\label{sec_conclusion}

The lesson of the paper is that low annuity demand does not necessarily reflect pessimistic survival beliefs: it can reflect limited trust in the life table, which life-expectancy information alone may not repair. A household that fears that the life table is misspecified wants consumption that declines with age, has a demand for a level annuity that converges to zero as the fear grows, and leaves the market completely if, in addition, wealth left at death has value (under the conditions of Proposition~\ref{prop_dynamic}(ii)). In a calibrated model, fear alone falls short of explaining low demand quantitatively, but alongside the price loads of annuity markets a moderate fear brings the money's worth at which demand halves into the observed range.

The first open problem is to measure that trust. Doing so requires two things: a test of the reference mortality model based on repeated observations of aggregate mortality and survey evidence on how trust varies across households and with health, cognition and financial literacy. The test can bound the degree of fear that a retiree could reasonably entertain.

The second open problem concerns the supply side: insurers who price annuities with their own model, and who may themselves fear misspecification, would transmit their fear to prices, and the interaction between the insurer's and the household's worst cases remains to be studied.

\section*{Declaration of competing interest}
The authors declare that they have no known competing financial interests or personal relationships that could have appeared to influence the work reported in this paper.

\section*{Funding}
This work was supported by the Japan Society for the Promotion of Science [JSPS KAKENHI Grant Number JP20K13457] and the Zengin Foundation for Studies on Economics and Finance. The funding sources had no involvement in the study design, the analysis, the writing of the article, or the decision to submit it for publication.

\section*{Acknowledgments}
We thank Yang Shen and the participants at IME 2026 (Sungkyunkwan University) for their helpful comments and suggestions. All remaining errors are ours.

\section*{Declaration of generative AI and AI-assisted technologies in the manuscript preparation process}
During the preparation of this work, the authors used Claude (Anthropic), through Claude Code, in order to edit and restructure the English text, check proofs and numerical results, and search for and check the literature. After using this tool, the authors reviewed and edited the content as needed and take full responsibility for the content of the published article.

\bibliographystyle{econ-econometrica}
\bibliography{literature}

\newpage
\appendix
\counterwithin{equation}{section}
\counterwithin{figure}{section}
\counterwithin{table}{section}
\section*{Appendix}
Appendix~\ref{app:proofs} contains the proofs. Appendix~\ref{app:partial} allows a partial annuity in the static comparison, Appendix~\ref{app:dep} computes the detection-error probabilities, Appendix~\ref{app:numerics} describes the calibration, the numerical method, and the robustness checks, and Appendix~\ref{sec_background} extends the model to uncertainty about the mortality credit.

\section{Proofs}
\label{app:proofs}

\subsection{Bounds on the entropic value}

For a two-point random variable that equals $y_A$ with probability $p$ and $y_D$ with probability $1-p$, write $\CE^p_\theta[y_A;y_D]=-\theta\log\bigl(pe^{-y_A/\theta}+(1-p)e^{-y_D/\theta}\bigr)$, and $\CE^p_\infty[y_A;y_D]=py_A+(1-p)y_D$.

\begin{lemma}
\label{lem:ce}
For every $\theta>0$, $\min\{y_A,y_D\}\le\CE^p_\theta[y_A;y_D]\le y_D+\theta\log\frac{1}{1-p}$, and $\partial\CE^p_\theta/\partial y_A$ equals the worst-case probability $p^*=pe^{-y_A/\theta}/(pe^{-y_A/\theta}+(1-p)e^{-y_D/\theta})$.
\end{lemma}

\begin{proof}
The argument of the logarithm is at most $e^{-\min\{y_A,y_D\}/\theta}$ and at least $(1-p)e^{-y_D/\theta}$, which gives the two inequalities. The derivative follows by differentiating the logarithm.
\end{proof}

\subsection{Proof of Proposition~\ref{prop_static}}

\begin{proof}
\emph{Step 1 (expected utility).} By \eqref{eq:annuity_value_tau}, $\mathbb{E}_\pi[V_g]=u(b)\sum_\tau\pi(\omega_\tau)\sum_{t\le\tau}\delta^t=u(b)\sum_{t=0}^{T-1}\delta^tS_t=q\,u(b)$. Since $u$ is strictly concave with $u(0)=0$ and $q>1$, $u(qb)<q\,u(b)$, so $u(a)<\mathbb{E}_\pi[V_g]$.

\emph{Step 2 (monotonicity).} Let $w(\theta)=W_\theta(V_g)=-\theta\log\mathbb{E}_\pi[e^{-V_g/\theta}]$. Differentiating, $w'(\theta)=D_{\mathrm{KL}}(\mu^*_\theta\|\pi)$, the relative entropy of the worst case. Since $V_g(\omega_\tau)$ is strictly increasing in $\tau$ and $\pi$ has full support, $\mu^*_\theta\ne\pi$ for every $\theta<\infty$, so $w'(\theta)>0$.

\emph{Step 3 (limits).} As $\theta\to\infty$, $w(\theta)\to\mathbb{E}_\pi[V_g]>u(a)$; as $\theta\to0$, $w(\theta)\to\min_\tau V_g(\omega_\tau)=u(b)<u(qb)=u(a)$.

\emph{Step 4 (threshold).} By Steps~2 and~3 and continuity, there is a unique $\bar\theta\in(0,\infty)$ with $w(\bar\theta)=u(a)$, and $w(\theta)<u(a)$ if and only if $\theta<\bar\theta$. Since the lump sum is worth $W_\theta(V_f)=u(a)$ for every $\theta$, the household strictly prefers it if and only if $\theta<\bar\theta$.
\end{proof}

\subsection{Proof of Proposition~\ref{prop_dynamic}}

We first establish concavity, which makes the first-order condition at $b=0$ global.

\begin{lemma}[Concavity]
\label{lem_concavity}
For every $t$, $W_t(a_t\,|\,b)$ is jointly concave in $(a_t,b)$ and nondecreasing in $a_t$. Consequently, $b\mapsto W_0(a-qb\,|\,b)$ is concave on $[0,a/q]$: a negative right derivative at $b=0$ implies $b^*=0$, a zero one makes $b=0$ a maximizer, and a positive one rules out $b^*=0$.
\end{lemma}

\begin{proof}
We use two properties of the entropic operator $\CE^p_\theta[y_A;y_D]$. \emph{Property 1.} It is concave and strictly increasing in $(y_A,y_D)$: the map $y\mapsto\log\mathbb{E}[e^{y}]$ is convex by H\"older's inequality, so $-\theta\log\mathbb{E}[e^{-y/\theta}]$ is concave, and it is strictly increasing because $e^{-y/\theta}$ is strictly decreasing. \emph{Property 2.} If $y_A(\xi)$ and $y_D(\xi)$ are concave in a vector $\xi$, then $\xi\mapsto\CE^p_\theta[y_A(\xi);y_D(\xi)]$ is concave: for $\xi=\vartheta\xi_1+(1-\vartheta)\xi_2$, pointwise concavity and monotonicity give $\CE[y(\xi)]\ge\CE[\vartheta y(\xi_1)+(1-\vartheta)y(\xi_2)]$, and Property~1 gives $\CE[\vartheta y(\xi_1)+(1-\vartheta)y(\xi_2)]\ge\vartheta\CE[y(\xi_1)]+(1-\vartheta)\CE[y(\xi_2)]$.

We proceed by backward induction. The terminal value $W_T\equiv0$ is concave and nondecreasing. Suppose $W_{t+1}(a'\,|\,b)$ is jointly concave in $(a',b)$ and nondecreasing in $a'$. Next-period wealth $a'=R(a_t+b-c_t)$ is affine in $(a_t,b,c_t)$, so both the survival branch $W_{t+1}(R(a_t+b-c_t)\,|\,b)$ and the death branch $\nu u(R(a_t+b-c_t))$ are jointly concave in $(a_t,b,c_t)$, the latter because $u$ is concave and $\nu\ge0$. By Property~2, the continuation term is jointly concave in $(a_t,b,c_t)$, and so is the objective $u(c_t)+\delta\,\CE^{p_t}_\theta[\cdot\,;\cdot]$ in \eqref{eq:bellman_dynamic_annuity}. The constraint set $\{(a_t,b,c_t):0\le c_t\le a_t+b\}$ is convex. Maximizing a jointly concave function over $c_t$ on a convex set preserves concavity in the remaining variables: for $(a_t,b)=\vartheta(a_t^1,b^1)+(1-\vartheta)(a_t^2,b^2)$ with maximizers $c_t^1,c_t^2$, the choice $\vartheta c_t^1+(1-\vartheta)c_t^2$ is feasible at $(a_t,b)$ and attains at least $\vartheta W_t(a_t^1|b^1)+(1-\vartheta)W_t(a_t^2|b^2)$. Hence $W_t$ is jointly concave. It is nondecreasing in $a_t$ because a larger $a_t$ enlarges the feasible set and, for a given $c_t$, raises $a'$, which raises both branches. Finally, $b\mapsto(a-qb,b)$ is affine, so $b\mapsto W_0(a-qb\,|\,b)$ is concave.
\end{proof}

\begin{proof}[Proof of part (i)]
Fix $b$. Because $W_1(a'|b)\ge u(a'+b)\ge\nu u(a')$ (the survivor can consume everything at once, and continuation values are nonnegative), Lemma~\ref{lem:ce} gives $\nu u(a')\le\CE^{p_0}_\theta[W_1;\nu u]\le\nu u(a')+\theta\log\frac1{1-p_0}$. Maximizing over $c_0$ yields $V_0(b)\le W_0(a-qb|b)\le V_0(b)+\delta\theta\log\frac1{1-p_0}$ uniformly in $b$, where $V_0(b)=g(a-(q-1)b)$ and $g(w)=\max_{c_0\in[0,w]}\{u(c_0)+\delta\nu u(R(w-c_0))\}$ is the value of planning as if death occurred after date~0. Since $g$ is strictly increasing and $q>1$, $V_0$ is strictly decreasing in $b$. Given $\varepsilon>0$, let $\eta=V_0(0)-V_0(\varepsilon)>0$. For $\theta<\eta/(\delta\log\frac1{1-p_0})$ and every $b\ge\varepsilon$, $W_0(a-qb|b)\le V_0(\varepsilon)+\delta\theta\log\frac1{1-p_0}<V_0(0)\le W_0(a|0)$, so $b^*(\theta)<\varepsilon$.
\end{proof}

\begin{proof}[Proof of part (ii)]
\emph{Step 1 (limit plan).} The two inequalities make the maximizer $(c_0^\circ,a_1^\circ)$ of $g(a)$ unique, with $c_0^\circ\in(0,a)$ and $a_1^\circ>0$. \emph{Step 2 (convergence of the plan at $b=0$).} By the bounds in part (i), the robust optimum $(c_0^\theta,a_1^\theta)$ at $b=0$ satisfies $u(c_0^\theta)+\delta\nu u(a_1^\theta)\ge g(a)-\delta\theta\log\frac1{1-p_0}$, and since the objective of $g$ is continuous on a compact set with the unique maximizer $(c_0^\circ,a_1^\circ)$, every limit point of $(c_0^\theta,a_1^\theta)$ attains $g(a)$, so $(c_0^\theta,a_1^\theta)\to(c_0^\circ,a_1^\circ)$. \emph{Step 3 (concentration on early death).} Since $W_1(a_1|0)\ge u(a_1)$, the worst-case survival probability satisfies $p_0^*\le\frac{p_0}{1-p_0}\exp\{-(1-\nu)u(a_1^\theta)/\theta\}$, and $(1-\nu)u(a_1^\theta)\to(1-\nu)u(a_1^\circ)>0$; hence $p_0^*\to0$. This is the only step that uses $\nu<1$. \emph{Step 4 (sign).} Buy $\varepsilon$ units of the annuity and lower $c_0$ by $(q-1)\varepsilon$, which keeps $a_1$ unchanged. By Lemma~\ref{lem:ce} and Danskin's theorem, the right derivative of the objective at $b=0$ satisfies $D(\theta)\le-(q-1)u'(c_0^\theta)+\delta p_0^*K$, where $K=u'(0)\max(1,\delta R)^{T}\sum_{t=1}^{T-1}\delta^{t-1}$, a bound independent of $\theta$ on the marginal value of the payments from date~1 on. The right side converges to $-(q-1)u'(c_0^\circ)<0$, and concavity gives $b^*(\theta)=0$ for all small $\theta$.
\end{proof}

\begin{proof}[Proof of part (iii)]
Let $\nu=0$ and $\delta R=1$, and consider the robust optimum without annuities, $b=0$, along the survival path $(c_t,a_t)$. \emph{Step 1 (wealth is run down once).} (Step 1 of the proof of Lemma~\ref{lem_rightderiv} below proves these properties of the plan for $\delta R\le1$ without using this proposition.) Let $L$ be the first date with $a_{L+1}=0$. Without annuity income, once $a_{L+1}=0$ the household has nothing left, so $c_t=0$ for all $t>L$. For $t\le L$, $c_t>0$: if $c_t=0$ with $a_{t+1}>0$, the first-order condition would require $u'(0)\le p_t^*u'(c_{t+1})<u'(0)$. \emph{Step 2 (Euler equations).} For $t<L$ saving is interior, and Lemma~\ref{lem:ce} with the envelope condition gives $u'(c_t)=\delta Rp_t^*u'(c_{t+1})=p_t^*u'(c_{t+1})$; the death branch contributes nothing because $\nu=0$. Hence $S_t^*u'(c_t)=u'(c_0)$ for $t\le L$. \emph{Step 3 (no tilting after wealth is run down).} For $s\ge L$ the survival branch has $a_{s+1}=0$ and $b=0$, so its value is $0=\nu u(0)$; both branches are equal, $p_s^*=p_s$, and $S_t^*=S_L^*S_t/S_L$ for $t\ge L$. \emph{Step 4 (sign).} Buy $\varepsilon$ units of the annuity and lower $c_0$ by $(q-1)\varepsilon$; the stream adds $\varepsilon$ to consumption at every later date while alive. The right derivative of the objective is at least
\begin{equation*}
D=-(q-1)u'(c_0)+\sum_{t=1}^{T-1}\delta^tS_t^*u'(c_t),\qquad q-1=\sum_{t=1}^{T-1}\delta^tS_t.
\end{equation*}
For $1\le t\le L$, Step 2 makes the $t$-th term equal to $\delta^tu'(c_0)(1-S_t)\ge0$. For $t>L$, Steps 2 and 3 give $\delta^tS_t^*u'(0)-\delta^tS_tu'(c_0)=\delta^tS_tu'(c_0)\bigl[u'(0)/(S_Lu'(c_L))-1\bigr]>0$, because $u'(0)>u'(c_L)$ and $S_L\le1$. Since $0<S_1<1$, the term for $t=1$ is strictly positive in either case, so $D>0$, and concavity rules out $b^*=0$. The argument holds for every $\theta\in(0,\infty]$.
\end{proof}

The next lemma shows that the lower bound used in Step~4 is the right derivative itself when $\delta R\le1$, which gives a test for exact non-participation that does not rely on a grid; Appendix~\ref{app:numerics} applies it with $\delta R<1$.

\begin{lemma}[Right derivative at $b=0$]
\label{lem_rightderiv}
Let $\nu=0$, $\delta R\le1$, $a>0$ and $\theta\in(0,\infty]$. Let $(c_t)$ be the optimal consumption along the survival path at $b=0$, $S^*_t$ the worst-case survival curve along it, and $D=\sum_{t=0}^{T-1}\delta^tS^*_tu'(c_t)-q\,u'(c_0)$. Then $W_0(a-qh\,|\,h)\le W_0(a\,|\,0)+hD$ for every $h\in[0,a/q]$, and $D$ is the right derivative of $b\mapsto W_0(a-qb\,|\,b)$ at $b=0$. Hence $b^*=0$ if $D<0$, and $b^*>0$ if $D>0$.
\end{lemma}

\begin{proof}
With $\nu=0$ the death branch is worth zero, so the plan matters only along the survival path. Because $\CE^{p_t}_\theta[\cdot\,;0]$ is continuous and nondecreasing, the recursive maximization in \eqref{eq:bellman_dynamic_annuity} equals the sequence problem $W_0(a-qh\,|\,h)=\max_cU_0(c)$ over sequences $c=(c_t)_{t<T}\ge0$ with $B_t(c):=\sum_{s\le t}R^{-s}(c_s-h)\le a-qh$ for every $t$ (equivalently $a_{t+1}\ge0$), where $U_t(c)=u(c_t)+\delta\,\CE^{p_t}_\theta[U_{t+1}(c);0]$ and $U_T\equiv0$; along an optimal plan $W_{t+1}(a_{t+1}\,|\,h)=U_{t+1}(c)$, so $p^*_t$ and $S^*_t$ are computed from $U_{t+1}(c)$. The feasible set is compact and $U_0$ is continuous and strictly concave, because $u$ is strictly concave and $\CE^{p_t}_\theta[\cdot\,;0]$ is concave and strictly increasing for $t<T-1$; hence the optimum exists and is unique. Let $c$ be the optimum at $h=0$, $a_t$ its wealth, and $m_t=(\delta R)^tS^*_tu'(c_t)$, with $m_T=0$ (since $p^*_{T-1}=0$). Here $u'>0$ because $u$ is strictly increasing and concave, and $S^*_t>0$ for $t<T$ because $p^*_s>0$ for $s<T-1$. Because $u$ is concave and $\CE^{p_t}_\theta[\cdot\,;0]$ is concave and increasing with derivative $p^*_t$ (Lemma~\ref{lem:ce}), induction gives $U_0(c')\le U_0(c)+\sum_tR^{-t}m_t(c'_t-c_t)$ for every feasible $c'$. \emph{Step 1 (shape of the plan).} Lowering $c_t$ by $\varepsilon$ and raising $c_r$ by $R^{r-t}\varepsilon$ ($r>t$) changes $U_0$ at the rate $R^{-t}(m_r-m_t)$ and is feasible if $c_t>0$; the reverse move changes $U_0$ at the rate $R^{-t}(m_t-m_r)$ and is feasible if $c_r>0$ and $a_{t+1},\dots,a_r>0$. (a) If $c_t>0$, optimality gives $m_{t+1}\le m_t$. If $c_t=0$, then $m_{t+1}/m_t=\delta Rp^*_tu'(c_{t+1})/u'(0)\le1$, because $\delta R\le1$, $p^*_t\le1$ and $u'$ is decreasing, with strict inequality if $c_{t+1}>0$, because $u'$ is strictly decreasing. Hence $\pi$ is nonincreasing. (b) $a_T=0$, since otherwise raising $c_{T-1}$ is feasible and raises $U_0$. (c) If $a_{t+1}>0$, then $c_{t+1}>0$: otherwise wealth stays positive, $a_{r+1}=Ra_r>0$, until the first date $s>t+1$ with $c_s>0$, which exists by (b); then $m_s<m_{s-1}\le m_t$ by (a), and moving consumption from $s$ to $t$ is feasible and raises $U_0$. Hence moving consumption from $t+1$ to $t$ is feasible, $m_{t+1}\ge m_t$, and $m_{t+1}=m_t$. (d) $c_0>0$: otherwise $a_1=Ra>0$, so $c_1>0$ and $m_1=m_0$ by (c), contradicting the strict inequality in (a). \emph{Step 2 (upper bound).} For a feasible $c'$ at $h$, $\sum_{s\le t}R^{-s}(c'_s-c_s)\le h\bigl(\sum_{s\le t}R^{-s}-q\bigr)+R^{-t-1}a_{t+1}$. With $m_T=0$, summation by parts, $m_t-m_{t+1}\ge0$ and $(m_t-m_{t+1})a_{t+1}=0$ (Step 1(b),(c)) give $\sum_tR^{-t}m_t(c'_t-c_t)\le h\sum_t(m_t-m_{t+1})\bigl(\sum_{s\le t}R^{-s}-q\bigr)=h\bigl(\sum_tR^{-t}m_t-qm_0\bigr)=hD$. Applied to the optimum at $h$, this gives $W_0(a-qh\,|\,h)\le W_0(a\,|\,0)+hD$. \emph{Step 3 (lower bound).} Since $c_0>0$, the plan $c_0+(1-q)h$, $c_t+h$ for $t\ge1$ is feasible at $h$ for small $h$ and leaves wealth unchanged, and its value is $W_0(a\,|\,0)+hD+o(h)$. Hence $W_0(a\,|\,0)+hD+o(h)\le W_0(a-qh\,|\,h)\le W_0(a\,|\,0)+hD$, and the right derivative equals $D$. If $D<0$, Step 2 gives $W_0(a-qh\,|\,h)<W_0(a\,|\,0)$ for every $h>0$; if $D>0$, Step 3 gives a profitable small purchase.
\end{proof}

\begin{proof}[Proof of Proposition~\ref{rem_oneperiod}]
The feasible set is compact, because wealth along the survival path is bounded by $a\prod_{s<T-1}(R/p_s)$, and the objective is continuous, so an optimal plan exists. With $\nu=0$ the death branch equals $0$ whatever the household holds, so the value of a plan is $U_0(c)$, defined as in the proof of Lemma~\ref{lem_rightderiv} with $U_t(c)=u(c_t)+\delta\,\CE^{p_t}_\theta[U_{t+1}(c);0]$ and $U_T\equiv0$ (for $\theta=\infty$, $\CE^{p_t}_\infty[v;0]=p_tv$); it depends only on consumption along the survival path. Wealth at $t+1$ along the survival path is $R(y_t+z_t)+Rz_t(1/p_t-1)$. Suppose a plan has $y_t>0$ at a date $t<T-1$. Because $p_t<1$, moving $y_t$ into annuities raises $a_{t+1}$ by $Ry_t(1/p_t-1)>0$, and consuming the increase at $t+1$ leaves all later choices feasible and raises $u(c_{t+1})$, because $u$ is strictly increasing, and hence $U_{t+1}(c)$. Because $\CE^{p_s}_\theta[\cdot\,;0]$ is strictly increasing for $p_s>0$, the increase propagates to $U_0(c)$, so the plan is strictly suboptimal.
\end{proof}

\subsection{Proof of Proposition~\ref{prop_background_risk} and the exact two-point case}

\begin{proof}[Proof of Proposition~\ref{prop_background_risk}]
The setup, the shocks $\tilde\epsilon_t$ and the threshold $\theta^*_t$ are defined in Appendix~\ref{sec_background}. Apply \eqref{eq_mp} to the joint distribution of the death date and the shocks. Conditional on survival to $t$, the discounted utility depends on $\tilde\epsilon_t$ only through $\delta^tu(b_t)$, which under the approximation equals $\delta^t\bigl(u(b)+b\,u'(b)\,\tilde\epsilon_t\bigr)$. The worst-case density of $\tilde\epsilon_t$ given survival to $t$ is therefore proportional to $\exp\{-\delta^tb\,u'(b)\,\epsilon/\theta\}\exp\{-(\epsilon-\mu_\epsilon)^2/(2\sigma_\epsilon^2)\}$, and completing the square shows that it is normal with variance $\sigma_\epsilon^2$ and mean \eqref{eq:distorted_premium}. The comparative statics and the threshold follow directly. Without the approximation, the payment $b(1+\tilde\epsilon_t)$ is negative with positive probability. For normalized CARA utility $u(c)=(1-e^{-\alpha c})/\alpha$, defined for all real $c$, $\exp\{-\delta^tu(b_t)/\theta\}$ grows like $\exp\{\kappa e^{-\alpha b\epsilon}\}$ as $\epsilon\to-\infty$ for some $\kappa>0$, which dominates the normal density, so $\mathbb{E}_\pi[e^{-V/\theta}]=\infty$ and the exact value is $-\infty$. If $u$ is twice differentiable at $b$, keeping the second-order term $\frac12b^2u''(b)\epsilon^2$ in the expansion makes the worst-case density normal with mean $(\mu_\epsilon/\sigma_\epsilon^2-\delta^tb\,u'(b)/\theta)/(1/\sigma_\epsilon^2+\delta^tb^2u''(b)/\theta)$ whenever the denominator is positive. At $\theta=\theta^*_t$ the denominator equals $(1-\mu_\epsilon\rho(b))/\sigma_\epsilon^2$, where $\rho(b)=-b\,u''(b)/u'(b)$ is relative risk aversion at $b$; hence, if $\mu_\epsilon\rho(b)<1$, the mean is zero exactly at $\theta=\theta^*_t$, and it is negative for $\theta$ between $\delta^t\sigma_\epsilon^2b^2|u''(b)|$ and $\theta^*_t$, below which the second-order value is $-\infty$. In our calibration $1-\mu_\epsilon\rho(b)$ is close to one.
\end{proof}

\paragraph{Exact two-point case.} We verify the comparative statics of Proposition~\ref{prop_background_risk} without approximation for a bounded shock. Let $\tilde\epsilon_t$ take the values $\epsilon^\pm=\mu_\epsilon\pm\sigma_\epsilon$ with reference probability $1/2$ each, independently across dates, so that its mean and variance match the normal case, and assume $1+\epsilon^->0$ so that payments are positive. Let $u^\pm=u(b(1+\epsilon^\pm))$, let $\Delta u=u^+-u^->0$, and let $x_t=\delta^t/\theta$.

\begin{proposition}[Exact two-point shock]
\label{prop_background_exact}
Let $u$ satisfy Assumption~\ref{ass_vol}. Conditional on survival to date $t$, and for $\sigma_\epsilon>0$:
\begin{enumerate}
\item[(i)] the worst-case probability of the low payout is $\bigl(1+e^{-x_t\Delta u}\bigr)^{-1}>\frac12$, and the worst-case mean of the shock is $\mu_\epsilon-\sigma_\epsilon\tanh(x_t\Delta u/2)<\mu_\epsilon$;
\item[(ii)] the worst-case mean is strictly decreasing in $1/\theta$, and it is negative if and only if $1/\theta>2\,\mathrm{artanh}(\mu_\epsilon/\sigma_\epsilon)/(\delta^t\Delta u)$, which requires $\sigma_\epsilon>\mu_\epsilon$;
\end{enumerate}
and (iii) if $u$ is differentiable, the robust value of the annuity is strictly decreasing in $\sigma_\epsilon$, holding $\mu_\epsilon$ fixed, on $\sigma_\epsilon\in(0,1+\mu_\epsilon)$.
\end{proposition}

\begin{proof}
(i) Given survival to $t$, the discounted utility depends on $\tilde\epsilon_t$ only through $\delta^tu(b_t)$, so the worst-case probability of each value is proportional to $\frac12e^{-x_tu^\pm}$. Since $u^-<u^+$, the low payout receives probability $e^{-x_tu^-}/(e^{-x_tu^-}+e^{-x_tu^+})=(1+e^{-x_t\Delta u})^{-1}>\frac12$. The worst-case mean is $\mu_\epsilon-\sigma_\epsilon\bigl(2(1+e^{-x_t\Delta u})^{-1}-1\bigr)=\mu_\epsilon-\sigma_\epsilon\tanh(x_t\Delta u/2)$, using $2/(1+e^{-x})-1=\tanh(x/2)$. (ii) $\Delta u$ does not depend on $\theta$, $x_t$ is proportional to $1/\theta$, and $\tanh$ is strictly increasing; the mean is negative if and only if $\tanh(x_t\Delta u/2)>\mu_\epsilon/\sigma_\epsilon$, which has a solution if and only if $\mu_\epsilon/\sigma_\epsilon<1$. (iii) For a given death state $\omega_\tau$, the shocks are independent and the discounted utility is additively separable, so $\mathbb{E}[e^{-V(\omega_\tau)/\theta}\mid\omega_\tau]=\prod_{t=0}^{\tau}\Phi_t(\sigma_\epsilon)$ with $\Phi_t(\sigma_\epsilon)=\frac12e^{-x_tu^-}+\frac12e^{-x_tu^+}$. Since $u^\pm=u(b(1+\mu_\epsilon\pm\sigma_\epsilon))$,
\begin{equation*}
\frac{d\Phi_t}{d\sigma_\epsilon}=\frac{x_tb}{2}\Bigl(u'\bigl(b(1+\epsilon^-)\bigr)e^{-x_tu^-}-u'\bigl(b(1+\epsilon^+)\bigr)e^{-x_tu^+}\Bigr)>0,
\end{equation*}
because $b(1+\epsilon^-)<b(1+\epsilon^+)$, so that $u'(b(1+\epsilon^-))>u'(b(1+\epsilon^+))>0$ by strict concavity and $e^{-x_tu^-}>e^{-x_tu^+}$ by monotonicity. Hence each conditional expectation, and their $\pi$-weighted sum $\mathbb{E}_\pi[e^{-V/\theta}]$, is strictly increasing in $\sigma_\epsilon$, and the robust value $-\theta\log\mathbb{E}_\pi[e^{-V/\theta}]$ is strictly decreasing in $\sigma_\epsilon$.
\end{proof}

In the baseline HARA calibration of Figure~\ref{fig_background_cara}, the exact threshold for $1/\theta$ in Proposition~\ref{prop_background_exact}(ii) exceeds the linearized threshold $1/\theta^*_t$ of Proposition~\ref{prop_background_risk} by 15\% at $\sigma_\epsilon=0.10$ and by 4\% at $\sigma_\epsilon=0.30$, because of the nonlinearity of $\tanh$. For normalized CARA utility, $\Delta u=\Delta Y/\alpha$ with $Y^\pm=e^{-\alpha b(1+\epsilon^\pm)}$ and $\Delta Y=Y^--Y^+$, so that $x_t\Delta u=\beta_t\Delta Y$ with $\beta_t=\delta^t/(\alpha\theta)$. Expanding $\Delta u$ and $\tanh$ in $\sigma_\epsilon$ recovers the linearized mean \eqref{eq:distorted_premium} up to terms of order $\sigma_\epsilon^4$, with the marginal utility evaluated at $b(1+\mu_\epsilon)$ instead of $b$.

\section{A partial annuity in the static comparison}
\label{app:partial}

Section~\ref{sec_static} compares a full annuity with a lump sum. Consider also the act $h$ that pays half of the lump sum at retirement and buys an annuity with the other half, so that it pays $a/2+b/2$ at date 0 and $b/2$ at every later date while alive, with the same payment convention as $g$. Its discounted utility, $V_h(\omega_\tau)=u(a/2+b/2)+u(b/2)\sum_{t=1}^\tau\delta^t$, is strictly increasing in $\tau$, so the argument of Proposition~\ref{prop_static} applies verbatim.

\begin{lemma}
\label{lem_partial}
Under the assumptions of Proposition~\ref{prop_static}, there is a unique $\bar\theta_h$ such that the household strictly prefers the lump sum $f$ to the partial annuity $h$ if and only if $\theta<\bar\theta_h$, provided $\mathbb{E}_\pi[V_h]>u(a)$.
\end{lemma}

Because $V_h$ varies less with the length of life than $V_g$, the worst case penalizes $h$ less than $g$, and a household with intermediate fear can prefer $h$ to both $f$ and $g$; with the baseline utility of Section~\ref{sec_quant} and $b$ equal to the expected-utility annuity of the dynamic model, the household prefers $g$ for $1/\theta<0.15$, $h$ for $0.15<1/\theta<10$, and $f$ beyond, so the static comparison reproduces the ordering from full annuitization through partial annuitization to the lump sum as fear grows.

\section{Detection-error probabilities}
\label{app:dep}

To translate $\theta$ into statistical terms, we follow \citet{HS_2008} and ask how difficult it is to distinguish the worst-case model from the reference model on the basis of data. The detection-error probability does not estimate $\theta$; it measures whether the worst-case survival model implied by a given $\theta$ could be told apart from the life table.

\subsection{Unconditional distributions of the death date}

The observable outcome is the realized death state $\omega_\tau$, $\tau\in\{0,\dots,T-1\}$. Under the reference model, the conditional survival probabilities $\{p_t\}$ of \eqref{eq:survival_prob_force_mortality} induce the distribution \eqref{eq:pi_from_survival}, $\pi(\omega_\tau)=\bigl(\prod_{s<\tau}p_s\bigr)(1-p_\tau)$. The worst case induces conditional survival probabilities $\{p_t^*\}$, and with them
\begin{equation}
\label{eq_q_dist}
\tilde\pi(\omega_\tau)=\Bigl(\prod_{s=0}^{\tau-1}p^*_s\Bigr)(1-p^*_\tau),\qquad\tau=0,\dots,T-1.
\end{equation}
Since $p_{T-1}=0$ implies $p^*_{T-1}=0$, both $\pi$ and $\tilde\pi$ sum to one by telescoping. The worst-case model depends on the act and on the model. In Section~\ref{sec_static}, $\tilde\pi=\mu^*_\theta$ is the exponential tilt of $\pi$ by $V_g$, and $p^*_t=\tilde\pi(\{\tau>t\})/\tilde\pi(\{\tau\ge t\})$. In Section~\ref{sec_dynamic}, $p^*_t$ is the one-step worst-case survival probability along the optimal plan; the resulting $\tilde\pi$ differs from a single exponential tilt of $\pi$ because the household re-evaluates the survival model at every date.

\subsection{Likelihood ratio and error types}

Suppose an observer sees the realized state $\omega_\tau$ and uses the log-likelihood ratio
\[
L(\omega_\tau)=\log\bigl(\tilde\pi(\omega_\tau)/\pi(\omega_\tau)\bigr)
\]
to decide between the two models, selecting $\tilde\pi$ when $L>0$ and $\pi$ when $L<0$, and choosing either with probability $\frac12$ when $L=0$. The type~I error is the probability of selecting $\tilde\pi$ when $\pi$ is true, $e_I=\pi(L>0)+\frac12\pi(L=0)$, and the type~II error is the probability of selecting $\pi$ when $\tilde\pi$ is true, $e_{II}=\tilde\pi(L<0)+\frac12\tilde\pi(L=0)$. The detection-error probability is
\begin{equation}
\label{eq_dep}
p_e=\tfrac12\bigl(e_I+e_{II}\bigr)=\tfrac12\Bigl(1-\sum_\omega\bigl(\tilde\pi(\omega)-\pi(\omega)\bigr)^+\Bigr)=\tfrac12\bigl(1-\mathrm{TV}(\pi,\tilde\pi)\bigr)\le\tfrac12,
\end{equation}
where $\mathrm{TV}$ is the total variation distance. A detection-error probability close to $\frac12$ means that the two models are nearly indistinguishable; following \citet[p.~1115]{HS_2011}, values of $0.1$ or more are regarded as reasonable degrees of model uncertainty.

\begin{lemma}
\label{lem_dep_monotone}
For the static worst case $\tilde\pi_s\propto\pi e^{-sV}$ with $s=1/\theta$, $p_e$ is nonincreasing in $s$.
\end{lemma}

\begin{proof}
By \eqref{eq_dep}, $p_e=\frac12\bigl(1-\mathrm{TV}(\pi,\tilde\pi_s)\bigr)$, so it suffices to show that $\mathrm{TV}(\pi,\tilde\pi_{s_1})\le\mathrm{TV}(\pi,\tilde\pi_{s_2})$ whenever $0\le s_1\le s_2$. \emph{Step 1 (total variation is the largest excess).} For every set $B\subseteq\Omega$, $\tilde\pi(B)-\pi(B)\le\sum_{\omega\in B}\bigl(\tilde\pi(\omega)-\pi(\omega)\bigr)^+\le\mathrm{TV}(\pi,\tilde\pi)$, with equality for $B=\{\tilde\pi>\pi\}$. \emph{Step 2 (the excess set is a lower set of $V$).} Let $s>0$ and $B_s=\{\tilde\pi_s>\pi\}$. Since $\tilde\pi_s(\omega)/\pi(\omega)=e^{-sV(\omega)}/\mathbb{E}_\pi[e^{-sV}]$ is decreasing in $V(\omega)$, $\omega\in B_s$ and $\omega'\notin B_s$ imply $V(\omega)<V(\omega')$. For $s=0$, $\tilde\pi_0=\pi$ and $B_0$ is empty. \emph{Step 3 (the mass of a lower set rises with $s$).} Let $B$ satisfy $V(\omega)\le V(\omega')$ for all $\omega\in B$ and $\omega'\notin B$, let $s_1\le s_2$, and write $N_i=\sum_{\omega\in B}\pi(\omega)e^{-s_iV(\omega)}$ and $M_i=\sum_{\omega\notin B}\pi(\omega)e^{-s_iV(\omega)}$. Then
\begin{equation*}
N_2M_1-N_1M_2=\sum_{\omega\in B}\sum_{\omega'\notin B}\pi(\omega)\pi(\omega')\Bigl(e^{-s_2V(\omega)-s_1V(\omega')}-e^{-s_1V(\omega)-s_2V(\omega')}\Bigr)\ge0,
\end{equation*}
because the first exponent exceeds the second by $(s_2-s_1)\bigl(V(\omega')-V(\omega)\bigr)\ge0$. Hence $\tilde\pi_{s_1}(B)=N_1/(N_1+M_1)\le N_2/(N_2+M_2)=\tilde\pi_{s_2}(B)$. \emph{Step 4 (conclusion).} Take $B=B_{s_1}$. By Steps 1--3, $\mathrm{TV}(\pi,\tilde\pi_{s_1})=\tilde\pi_{s_1}(B)-\pi(B)\le \tilde\pi_{s_2}(B)-\pi(B)\le\mathrm{TV}(\pi,\tilde\pi_{s_2})$.
\end{proof}

\subsection{What a single lifespan can reveal}

The original applications of detection-error probabilities observe a long time series drawn from either model, so that $e_I$ and $e_{II}$ depend on the sample length. A household's death date is observed once, and \eqref{eq_dep} uses a single realization. A single lifespan carries little information, so $p_e$ is a lenient test. With $N$ independent lifespans, the detection-error probability falls quickly: for the dynamic worst case at the point where demand halves, it is 26\% with one lifespan, 8\% with five, and 0.2\% with twenty. We therefore report life expectancy as the main measure of the distortion and the detection-error probability as a secondary one. Detection-error probabilities based on repeated annual observations of aggregate mortality, summarized by a period mortality index, are closer to the original time-series use of \citet{HS_2008} and are the subject of ongoing work.

\section{Calibration, numerical method, and robustness}
\label{app:numerics}

\paragraph{Calibration.} The force of mortality follows the Gompertz law $\lambda_{x+t}=w_1e^{w_2(x+t)}$ with the estimates of \citet{LSS_2025} for the 2015--2019 U.S.\ Human Mortality Database life table, $\hat w_1=8.10\times10^{-5}$ and $\hat w_2=8.25\times10^{-2}$ for males, and $x=65$. Integrating the hazard over one period gives
\begin{equation}
\label{eq:gompertz_pt}
p_t=\exp\Bigl(-\frac{w_1(e^{w_2}-1)}{w_2}e^{w_2(x+t)}\Bigr).
\end{equation}
We truncate at $T=40$ (age 105). The baseline uses normalized HARA utility $u(c)=\frac{k}{A(k-1)}\bigl[1-(1+Ac/k)^{1-k}\bigr]$, which satisfies Assumption~\ref{ass_vol} with $u'(0)=1$, equals a shifted CRRA utility with curvature $k$ and shift $k/A$ up to a positive affine transformation, and converges to normalized CARA utility with coefficient $A$ as $k\to\infty$. We set $k=2$ and $k/A=7.5$, so that relative risk aversion $Ac/(1+Ac/k)$ is about one at the consumption $c\approx7.4$ of the expected-utility plan. The discount factor is $\delta=e^{-0.03}$ as in \citet{LSS_2025}, $R=1/\delta$, wealth is $a=100$, and the annuity is priced at the actuarially fair value \eqref{eq_fair}. Table~\ref{tab_robustness} reports results for $k=5$, for $k/A=2.5$, for the interest rate $R=e^{0.019}$ of \citet{LSS_2025}, for the female life table ($\hat w_1=5.01\times10^{-5}$, $\hat w_2=8.39\times10^{-2}$), and for normalized CARA utility with $\alpha=0.003$.

\paragraph{Numerical method.} We solve \eqref{eq:bellman_dynamic_annuity} by backward induction on a grid of 1{,}200 points for liquid wealth, concentrated near zero, choosing next-period wealth on the grid. For each $\theta$, $b^*$ maximizes $W_0(a-qb|b)$ by bounded scalar optimization, and $b^*=0$ is reported when $W_0(a|0)\ge W_0(a-qb^*|b^*)$. The worst-case survival curve is computed by simulating the optimal policy forward and recording $p_t^*$. Points at which demand halves or reaches zero are located by bisection in $1/\theta$, in the load $\ell$, or in $\nu$. Pessimistic beliefs are modeled as survival probabilities $p_t^m$ for a constant multiple $m$ of the force of mortality, with the annuity priced under the life table. Detection-error probabilities with $N$ lifespans are computed by Monte Carlo with 200{,}000 draws from each model. The code uses the terminal condition $W_T\equiv0$ and $p_{T-1}=0$ of Section~\ref{sec_model}. At the points we checked, results on grids of 1{,}200 and 2{,}500 points agree to the reported precision. For $1/\theta>5$ the differences in value across purchases fall below the accuracy of the grid, so the figures stop at $1/\theta=5$; beyond that range we establish exact non-participation with Lemma~\ref{lem_rightderiv} (see the next paragraph). The code for the computations and figures was written with the assistance of Claude Code (Anthropic; Claude Opus 5.5) and checked by the authors, including against independent implementations. The code is available from the corresponding author on request.

% Table 3 (Appendix D). Generated by numerics/make_table_robustness_hara.py from robh_*.json (numerics/robustness_hara.py).
\begin{table}[tbp]
\centering\footnotesize
\caption{Robustness: the survival distortion and the price load that halve annuity demand}
\label{tab_robustness}
\begin{tabular}{@{}l rrrrr r rr@{}}
\toprule
 & \multicolumn{5}{c}{Fear alone} & Beliefs & \multicolumn{2}{c}{Money's worth} \\
\cmidrule(lr){2-6}\cmidrule(lr){7-7}\cmidrule(lr){8-9}
Configuration & $\Delta e_{65}$ & \shortstack{$\Pr^*$(alive\\at 75)} & $\lambda^*_{65}/\lambda_{65}$ & DEP$_1$ & DEP$_5$ & $\Delta e_{65}$ & no fear & 5-year fear \\
\midrule
Baseline: HARA, $k=2$, $k/A=7.5$ & 10.4 & 0.28 & 7.9 & 0.26 & 0.08 & 8.3 & 0.76 & 0.83 \\
$k=5$ & 13.2 & 0.11 & 12.2 & 0.17 & 0.02 & 11.1 & 0.70 & 0.75 \\
$k/A=2.5$ & 11.7 & 0.20 & 9.2 & 0.22 & 0.04 & 9.7 & 0.73 & 0.79 \\
\citet{LSS_2025}: $\delta R=0.989$ & 9.6 & 0.32 & 7.0 & 0.28 & 0.10 & 7.5 & 0.77 & 0.85 \\
Female life table & 11.6 & 0.37 & 9.0 & 0.26 & 0.08 & 9.0 & 0.79 & 0.84 \\
Normalized CARA, $\alpha=0.003$ & 1.4 & 0.72 & 1.4 & 0.47 & 0.43 & 1.4 & 0.95 & -- \\
\bottomrule
\end{tabular}
\begin{minipage}{0.95\linewidth}\vspace{3pt}\footnotesize
\textbf{Note:} Dynamic model of Section~\ref{sec_dynamic} with $\nu=0$, $a=100$, $T=40$, $\delta=e^{-0.03}$ and $R=1/\delta$ unless stated, Gompertz life table at 65 \citep{LSS_2025}. \emph{Fear alone}: at the degree of fear that halves demand at fair prices, the reduction in life expectancy at 65 of the worst case along the optimal plan ($\Delta e_{65}$), the worst-case probability of reaching 75 (life table: 0.76 for men, 0.83 for women), the worst-case multiple of the force of mortality at 65 ($\lambda^*_{65}/\lambda_{65}=\log p^*_0/\log p_0$), and detection-error probabilities with one and five lifespans (DEP$_1$, DEP$_5$; Appendix~\ref{app:dep}). \emph{Beliefs}: reduction in life expectancy at which an expected-utility household with a uniformly scaled force of mortality halves its demand. \emph{Money's worth}: value of annuity payments per premium dollar under the life table at which demand halves, without fear and with the fear whose worst case at fair prices lowers life expectancy by five years; ``--'' means that this fear alone already halves demand.
\end{minipage}
\end{table}

\paragraph{Boundaries of Proposition~\ref{prop_dynamic}.} The numbers in this paragraph use a finer grid of 2{,}500 points. In the baseline, $u'(0)=1$ and $u'(a)=(1+Aa/k)^{-k}\approx0.0049$, so with $\delta R=1$ the conditions of part (ii) hold for every $\nu\in(0.005,1)$. At $1/\theta=0.5$ demand is zero for $\nu=0.25$ and for $\nu=1$ (it is 1.71 and 1.04 at $1/\theta=0.1$); the second case lies outside part (ii). With $\nu=0$ demand stays positive ($b^*=0.006$ at $1/\theta=5$), as part (iii) states. With $\delta R=0.99$ and the annuity repriced fairly at the new interest rate, demand with $\nu=0$ falls from $6.6$ under expected utility to $0.15$ at $1/\theta=0.5$ and $0.02$ at $1/\theta=1.5$, and it is exactly zero from $1/\theta\approx6.73$. Because the differences in value at such small purchases are below the accuracy of the grid, we establish exact non-participation with Lemma~\ref{lem_rightderiv}: we compute the optimal plan at $b=0$ as the solution of the deterministic sequence problem along the survival path, without a wealth grid, and evaluate $D$. With $\delta R=0.99$, $D$ is $7.7\times10^{-4}$ at $1/\theta=5$ and $-8.9\times10^{-4}$, $-2.0\times10^{-3}$ and $-3.3\times10^{-3}$ at $1/\theta=10$, $20$ and $100$, against $q\,u'(c_0)\approx0.07$, and it changes sign at $1/\theta\approx6.73$; with $\delta R=1$ it is positive at every point we evaluate ($5.4\times10^{-3}$ at $1/\theta=5$, $3.4\times10^{-3}$ at $1/\theta=20$ and $2.3\times10^{-3}$ at $1/\theta=100$), as part (iii) states. Under normalized CARA utility with $\alpha=0.003$, the same computation gives exact non-participation from $1/\theta\approx0.0083$ with $\delta R=0.99$ ($D=-0.37$ at $1/\theta=0.1$), whereas $D>0$ with $\delta R=1$ ($0.53$ at $1/\theta=0.1$ and $0.18$ at $1/\theta=5$). Part (iii) therefore does not extend to $\delta R<1$ in our calibration, but it does not fail for every $\delta R<1$ either: $D$ collects positive terms from the dates before wealth runs out and negative terms only from later dates, and with $T=2$ and interior saving, $D=u'(c_0)(1-p_0)/R>0$ for every $\theta$ and every $\delta R\le1$.

\paragraph{One-period annuities and pessimistic beliefs.} With one-period fair annuities and $\nu=0$ (Proposition~\ref{rem_oneperiod}), all savings are annuitized, so that consumption along the survival path satisfies the budget constraint $\sum_tR^{-t}S_tc_t\le a$. Under expected utility it is flat at $a/q\approx7.42$, the payment of the fair level annuity. At the fear that halves the demand for the level annuity ($1/\theta=0.063$), it is 14.6 at 65 and 3.5 at 80, so the household saves less and the amount it annuitizes falls, although the share of savings in annuities stays one. Under pessimistic beliefs, with the force of mortality scaled uniformly as in Figure~\ref{fig_intro}, the right derivative of Lemma~\ref{lem_rightderiv}, evaluated with $\theta=\infty$ and the subjective survival curve (the proof applies unchanged), changes sign when life expectancy at 65 is reduced by 10.8 years, from which demand is exactly zero.

\paragraph{Later purchases and contract forms.} Table~\ref{tab_contracts} reports demand under three alternatives to the level annuity bought at 65, each computed as a deterministic optimization along the survival path. With $\nu=0$, a household that can buy level annuities at any later date, at prices that are fair conditional on survival, buys only at 65, and its demand equals the baseline at every degree of fear that we compute. This follows from the argument of Lemma~\ref{lem_rightderiv}: for $\theta<\infty$, the marginal value of a purchase at date $j\ge1$ is negative at the optimum, and if the household buys at 65 and liquid wealth is positive at dates $1,\dots,j$, it equals $m_0\bigl(q-\sum_{s<j}R^{-s}-R^{-j}q_j\bigr)<0$, where $q_j$ is the fair price at date $j$ of a unit of income from $j$ on and $m_0=u'(c_0)$; under expected utility the household is indifferent. A payout that declines with age fits the declining consumption path better and raises demand at a given fear, by a factor of about three for $1/\theta\ge0.18$ when the payment falls by 10\% a year, but demand still falls toward zero over the range we compute. With $\nu=0.5$, a guarantee period of ten years delays exact non-participation only from $1/\theta=0.215$ to $0.248$, whereas later purchases remove it: the household buys a small annuity between ages 68 and 72, when its liquid wealth runs low. An independent implementation reproduces the optimal purchases to six digits.

% Generated by numerics/make_table_contracts.py from later_purchase.json and contract_forms.json.
\begin{table}[tbp]
\centering\footnotesize
\caption{Annuity demand under fear for alternative contracts}
\label{tab_contracts}
\begin{tabular}{@{}lccccccc@{}}
\toprule
 & \multicolumn{4}{c}{$\nu=0$} & \multicolumn{3}{c}{$\nu=0.5$} \\ \cmidrule(lr){2-5}\cmidrule(l){6-8}
$1/\theta$ & level & later & $d=4\%$ & $d=10\%$ & level & later & $G=10$ \\
\midrule
0 & 100.0 & 100.0 & 100.0 & 100.0 & 97.0 & 97.0 & 99.4 \\
0.063 & 49.8 & 49.8 & 74.0 & 100.0 & 36.2 & 36.2 & 35.9 \\
0.18 & 13.1 & 13.1 & 21.3 & 39.1 & 3.2 & 4.0 & 4.9 \\
0.5 & 2.5 & 2.5 & 4.2 & 7.8 & 0 & 0.50 & 0 \\
5 & 0.080 & 0.080 & 0.13 & 0.25 & 0 & 0.016 & 0 \\
\bottomrule
\end{tabular}
\begin{minipage}{0.95\textwidth}
\footnotesize \textbf{Note:} Premiums paid for annuities, in present value at 65 under the life table, as a percentage of wealth, in the baseline calibration. \emph{level}: a level annuity bought at 65 only; \emph{later}: level annuities that can also be bought at any later date at prices that are fair conditional on survival; $d$: an annuity bought at 65 whose payment falls by the fraction $d$ each year; $G=10$: a level annuity bought at 65 whose payments in the first ten years go to the estate if the household dies; their present value is added to wealth at death, which is valued at $\nu u(\cdot)$. ``0'' means that demand is exactly zero.
\end{minipage}
\end{table}

\paragraph{Static comparison.} With the baseline utility, $a=100$ and the fair annuity $b=a/q\approx7.42$, the threshold of Proposition~\ref{prop_static} is $1/\bar\theta=1.24$, at which the worst case places probability 0.99 on death right after the first date and lowers life expectancy at 65 to 0.01 years.

\begin{figure}[tbp]
\centering
\includegraphics[width=0.72\textwidth]{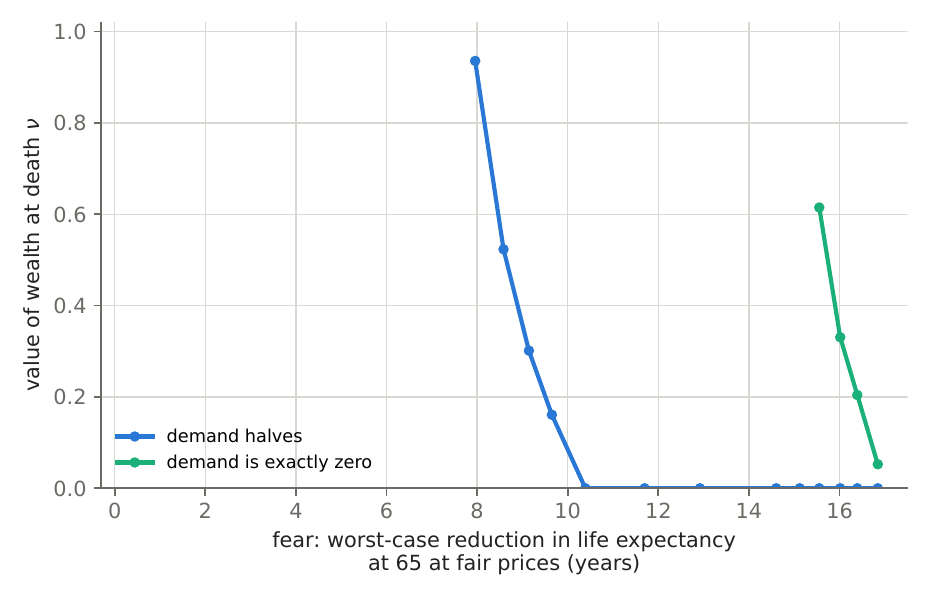}
\caption{Value of wealth at death at which annuity demand halves or vanishes}
\label{fig_bequest}
\begin{minipage}{0.95\textwidth}
\footnotesize \textbf{Note:} Value of wealth at death $\nu$ at which optimal demand falls to half of its expected-utility level without value at death, and to exactly zero, against the degree of fear, measured by the reduction in life expectancy at 65 of the worst case at fair prices with $\nu=0$. Prices are fair; calibration as in Figure~\ref{fig_intro}.
\end{minipage}
\end{figure}

\paragraph{Fear and the value of wealth at death.} Figure~\ref{fig_bequest} repeats the exercise of Section~\ref{sec_quant_load} with the value of wealth at death $\nu$ in place of the load. Without fear, demand neither halves nor vanishes for any $\nu\le1$. With fear, demand halves at $\nu=0.94$ when the worst case at fair prices lies 7.9 years below the life table, at $\nu=0.30$ when it lies 9.1 years below, and without any value of wealth at death at 10.4 years; demand is exactly zero for $\nu=0.62$ at 15.6 years.

\paragraph{CRRA utility.} With $u(c)=c^{1-\gamma}/(1-\gamma)$, background consumption $w=1$ in every period alive, $b=1$ and the fair lump sum, the static reversal of Proposition~\ref{prop_static} occurs at $1/\bar\theta\approx0.095$ for $\gamma=0.5$ and $0.035$ for $\gamma=0.9$, and does not occur for $\gamma=2$ or $\gamma=5$ for any $1/\theta\le10^6$. With logarithmic utility the sign of flow utility, and hence the result, depends on the units of consumption: with $w=1$ the reversal occurs at $1/\bar\theta\approx1.9$.

\section{Uncertainty about the mortality credit}
\label{sec_background}

Uncertainty about the mortality credit amplifies the effect of fear of misspecification on the value of the annuity. Annuity payouts in practice depend on aggregate mortality and on the insurer's pricing, so the household is also uncertain about the mortality credit. Let the annuity of Section~\ref{sec_static} pay $b_t=b(1+\tilde\epsilon_t)$ at date $t$ while the household is alive, where the shocks $\tilde\epsilon_t\sim\mathcal{N}(\mu_\epsilon,\sigma^2_\epsilon)$ are i.i.d., independent of the death date, and $\mu_\epsilon>0$ is the expected mortality credit. The household applies \eqref{eq_mp} jointly to the death date and the shocks.

\begin{proposition}[Perceived mortality credit]
\label{prop_background_risk}
Let $u$ satisfy Assumption~\ref{ass_vol} and be differentiable at $b>0$. Under the first-order approximation $u(b_t)\approx u(b)+b\,u'(b)\,\tilde\epsilon_t$, the worst-case mean of the date-$t$ shock, conditional on survival to $t$, is
\begin{equation}
\label{eq:distorted_premium}
\mathbb{E}^*[\tilde\epsilon_t\mid\tau\ge t]=\mu_\epsilon-\frac{\delta^t\,b\,u'(b)\,\sigma_\epsilon^2}{\theta},
\end{equation}
which is decreasing in $\sigma_\epsilon^2$ and in $1/\theta$, and negative if and only if $\theta<\theta^*_t:=\delta^t\,b\,u'(b)\,\sigma_\epsilon^2/\mu_\epsilon$.
\end{proposition}

The approximation is needed because normal shocks make the payment negative with positive probability, outside the domain of $u$; for normalized CARA utility, which extends to all real payments, the exact entropic value \eqref{eq_mp} of the annuity is $-\infty$ for every $\theta<\infty$ (Appendix~\ref{app:proofs}). The threshold is robust to the approximation: keeping second-order terms in $\tilde\epsilon_t$ changes the level of the worst-case mean but, provided $\mu_\epsilon\rho(b)<1$, which holds in our calibration, leaves the threshold $\theta^*_t$ unchanged, and with a bounded two-point shock the exact worst-case mean is $\mu_\epsilon-\sigma_\epsilon\tanh(\delta^t\Delta u/(2\theta))$, with $\Delta u>0$ defined in Proposition~\ref{prop_background_exact} (Appendix~\ref{app:proofs}), which turns negative at a finite threshold whenever $\sigma_\epsilon>\mu_\epsilon$.

\begin{figure}[tbp]
\centering
\includegraphics[width=0.72\textwidth]{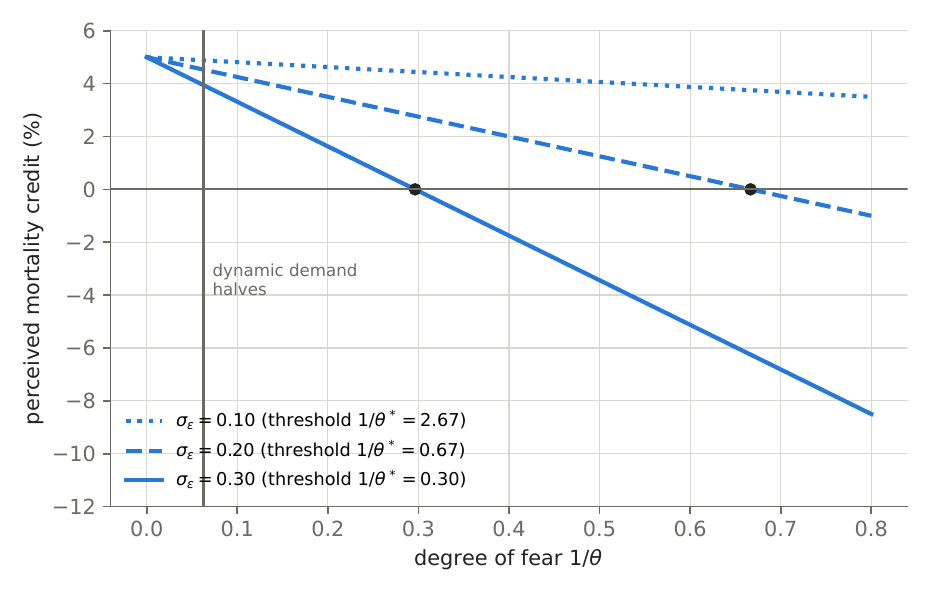}
\caption{Perceived mortality credit at the first date}
\label{fig_background_cara}
\begin{minipage}{0.95\textwidth}
\footnotesize \textbf{Note:} Worst-case mean of the mortality-credit shock at $t=0$, from \eqref{eq:distorted_premium}, for $\mu_\epsilon=0.05$, the baseline utility of Section~\ref{sec_quant}, and $b$ equal to the expected-utility annuity of the dynamic model. Dots mark the thresholds $1/\theta^*_0$; the vertical line marks the degree of fear at which dynamic demand halves.
\end{minipage}
\end{figure}

Uncertainty about the mortality credit therefore lowers the perceived value of the annuity at a given fear: the worst case now penalizes the annuity both through the length of life and through the size of each payment (Figure~\ref{fig_background_cara}). Because the payments at later dates are discounted, the distortion is strongest for the payments that arrive first. In the calibration, the fear that halves dynamic demand lowers the perceived mortality credit at the first date from 5\% to 3.9\% when $\sigma_\epsilon=0.30$, and the credit turns negative only at $1/\theta=0.30$, about five times that fear.

\end{document}